\documentclass[12pt]{article}

\usepackage[height=9in,width=6.5in]{geometry}

\usepackage[T1]{fontenc}
\usepackage{newtxtext}            
\usepackage{newtxmath}            
\usepackage[bb=libus]{mathalpha}  
\DeclareMathAlphabet{\mathbbup}{U}{msb}{m}{n}  
\usepackage{microtype}            

\DeclareSymbolFont{CMletters}{OML}{cmm}{m}{it}
\SetSymbolFont{CMletters}{bold}{OML}{cmm}{b}{it}
\DeclareMathSymbol{\star}{\mathbin}{CMletters}{"3F}
\usepackage{amsmath}
\numberwithin{equation}{section}

\usepackage[svgnames]{xcolor}

\usepackage{cite}
\usepackage[colorlinks,citecolor=teal,linkcolor=olive,urlcolor=Blue,
            linktocpage,pagebackref]{hyperref}
\hypersetup{pdftitle={Chern--Simons origin of Sen's action and its n`on-Abelian generalisation},
            pdfauthor={Klaus Bering, Subhroneel Chakrabarti, Ond\v{r}ej Hul\'ik}}

\renewcommand{\title}[1]{\vbox{\centering\LARGE #1\par}\vspace{5mm}}
\renewcommand{\author}[1]{\vbox{\centering #1\par}\vspace{5mm}}
\newcommand{\address}[1]{\vbox{\centering\itshape #1\par}\vspace{2mm}}
\newcommand{\email}[1]{\vbox{\centering #1\par}\vspace{5mm}}

\renewcommand{\d}{\mathop{}\!\mathrm{d}}  
\newcommand{\pull}{\iota^{*}}
\newcommand{\Om}{\Omega}
\newcommand{\cB}{\mathcal{B}}
\newcommand{\ext}{\operatorname{ext}}  
\newcommand{\cF}{\mathcal{F}}
\newcommand{\cG}{\mathcal{G}}  
\newcommand{\cM}{\mathcal{M}}
\newcommand{\cQ}{\mathcal{Q}}
\newcommand{\Pp}{P_{+}}
\newcommand{\Pm}{P_{-}}
\newcommand{\dadj}{\d^{\dagger}}
\newcommand{\hstar}{\widehat{\star}}
\newcommand{\hPp}{\widehat P_{+}}
\newcommand{\hPm}{\widehat P_{-}}

\begin{document}
\pagenumbering{roman}

\begin{titlepage}
\vspace*{0.5cm}

\title{Chern--Simons origin of Sen's action and its non-Abelian generalisation}

\author{Klaus Bering{\color{teal}\ensuremath{^{\,a}}}, Subhroneel Chakrabarti{\color{teal}\ensuremath{^{\,a}}}, Ondřej Hulík{\color{teal}\ensuremath{^{\,a \, ,\,b}}}}

\address{{\color{teal}${}^a$} Department of Theoretical Physics and Astrophysics,\\ Faculty of Science, Masaryk University, 611 37 Brno, Czech Republic}
\address{{\color{teal}${}^b$} Institute for Mathematics, Ruprecht-Karls-Universit\"at Heidelberg,\\ 69120 Heidelberg, Germany}
\email{\color{teal}{bering@physics.muni.cz, subhroneelc@sci.muni.cz, ondra.hulik@gmail.com}}

\begin{abstract}
We derive Sen's action for self-dual fluxes on the boundary of a doubled
Chern--Simons theory. Starting from the gauge-invariant edge action
of~Ref.~\cite{Arvanitakis:2022bnr}, we show that the difference
of two copies with the same boundary chirality reduces to Sen's action,
with the two Chern--Simons fields supplying the physical and the shadow
flux separately. Keeping the boundary Stueckelberg field explicit one
obtains in addition the potential--flux action of
Refs.~\cite{Chakrabarti:2025szy,Chakrabarti:2026rlw}, whose gauge choices
relate Sen's formulation to the description in terms of gauge potentials.
We extend the construction to curved spacetime, with independent metrics
for the two sectors, and to Abelian twisted self-duality. Finally, starting
from three-dimensional non-Abelian Chern--Simons theory we derive a
two-dimensional non-Abelian Sen-type action with a Wess--Zumino term, in
which the physical and the shadow sector are described by two decoupled
chiral WZW models.
\end{abstract}

\end{titlepage}
\hypersetup{pageanchor=true}
\pagenumbering{arabic}

\tableofcontents

\section{Introduction}
\label{sec:intro}

Self-dual fluxes are ubiquitous in string theory. Familiar examples are
the massless Ramond--Ramond (RR) five-form field strength of type IIB
superstring theory, the chiral tensor fields of six-dimensional
supergravity and of the M5-brane, and the chiral worldsheet bosons of the
heterotic string~\cite{Sen:2019qit,Gross:1985fr}. It is a long-standing
problem to incorporate self-duality in a local, manifestly
Lorentz-covariant action suitable for quantization. Within string theory
such an action for type IIB supergravity was given
in~\cite{Sen:2015nph}, motivated by the structure of covariant
superstring field theory~\cite{Sen:2015uaa}. The origin of Sen's action
in the low-energy limit of string field theory was later made explicit
in~\cite{Mamade:2025jbs}, where the quadratic massless RR action and its
leading two-derivative couplings to the NSNS fields were derived directly
from type II string field theory. Despite its stringy origin,
Sen's formalism applies to interacting self-dual forms in quantum field
theory in general, with or without coupling to gravity~\cite{Sen:2019qit}.\footnote{For
a comparison with other formulations, see~\cite{Evnin:2022kqn} and the
references therein.}

The quadratic kinetic structure of Sen's action has made a range of perturbative and
non-perturbative calculations accessible. These include
$T\bar T$ deformations of chiral bosons and their perturbative
renormalization~\cite{Chakrabarti:2020dhv,Chakrabarti:2022lnn},
T-duality~\cite{Chakrabarti:2023czz}, on-shell actions in
holography~\cite{Chakrabarti:2022jcb} and theories with electric and
magnetic charges~\cite{Aggarwal:2025fiq}. Its quantum and global structure
was studied through partition functions, flux sectors and conformal
field theory~\cite{Andriolo:2021gen,Lambert:2023qgs,Hull:2025rxy,Hull:2025bqo}.
Further developments include supersymmetric
extensions~\cite{Barbagallo:2022kbt}, couplings to self-dual
branes~\cite{Hull:2025yww} and compactification of the two-metric
theory~\cite{Lambert:2026ual}.

Chiral bosons famously arise also as boundary degrees of freedom of
Chern--Simons theory, the prime example being the Chern--Simons/WZW
correspondence~\cite{Witten:1988hf,Elitzur:1989nr,Moore:1989yh}.
This relation extends to higher chiral and duality-symmetric
forms~\cite{Belov:2006jd,Evnin:2023ypu,Fuentealba:2023usq}, and recent
constructions realize the scalar and form-field sectors of type IIB and
massive type IIA supergravity as boundary modes of topological
theories~\cite{Joung:2026ytq,Joung:2026tjm}. In particular the
gauge-invariant Chern--Simons edge completion for chiral bosons and its
generalization to Abelian higher forms were constructed
in~\cite{Arvanitakis:2022bnr}. The reductions given there yield several
chiral actions. Sen's action, however, is not among them. On the other
hand, the partition function computed directly from Sen's action
in~\cite{Andriolo:2021gen} recovers the expected chiral result,
compatible with the Chern--Simons boundary description, and the same
work explicitly proposed to seek a higher-dimensional Chern--Simons
origin of Sen's action. One of the main results of this article
is a systematic derivation of Sen's action from Chern--Simons theory at
the level of the local classical action.

The construction is guided by an unusual feature of Sen's action, which
it inherits from string field theory. In the free theory on flat
spacetime the physical degrees of freedom are carried by a self-dual flux
$\cQ$ which is independent off-shell, and its closure follows from the
equations of motion. The action contains in addition a $2n$-form $B$
whose independent degrees of freedom account for the shadow sector, which
comes with the opposite kinetic sign. The Hamiltonian analysis
of~\cite{Sen:2019qit} separates the physical and the shadow sector, with vanishing mixed Dirac
brackets and commuting quantum Hamiltonians, so the
decoupling holds both classically and in the canonical quantum theory.
In $4n+2$ dimensions the free theory describes two chiral $2n$-forms of
the same chirality with opposite signs in their Hamiltonians. For $n=0$
these are two chiral bosons.

To reproduce this structure we take two copies of the Abelian
higher-form edge completion of~\cite{Arvanitakis:2022bnr} with opposite overall signs and the same
boundary chirality. In mixed variables one of the fields enters the bulk
only linearly. Eliminating its interior components while keeping its
boundary value gives Sen's action directly. On-shell the boundary values
of the first and the second Chern--Simons field give the physical and the
shadow flux, respectively.

The second unusual feature of Sen's action is its non-standard coupling
to gravity. The physical metric has to couple \emph{only} to the physical
sector, while the shadow stays decoupled. In Sen's original action the
off-shell self-duality constraint uses a fixed Minkowski reference metric
and the physical metric enters through a metric-dependent
map~\cite{Sen:2015nph,Sen:2019qit}. The geometry of this coupling was
developed in~\cite{Andriolo:2020ykk} and extended to an arbitrary second
metric in~\cite{Hull:2023dgp}. After separating the sectors the physical
field couples to the physical metric and the shadow to the reference
metric. We show that this two-metric extension is reproduced
by choosing the corresponding boundary polarizations for the two bulk
copies.

Sen's action has also been embedded in the potential--flux
action~\cite{Chakrabarti:2025szy,Chakrabarti:2026rlw}. There the physical
flux is represented redundantly by a potential and a flux-like variable,
which comes with an additional higher-form gauge symmetry, the $h$-gauge
symmetry. Appropriate gauge choices recover either Sen's action or a
description in terms of potentials, the latter together with the
inherited chirality constraint and a residual gauge identification. The
potential description permits the familiar coupling to ordinary conserved
currents. Our doubled bulk construction gives this action as well, both
in flat and in curved backgrounds. Its additional gauge redundancy comes
from resolving the boundary flux into the pullback of a bulk field and
its Stueckelberg potential.

We then consider two extensions. Firstly, the Abelian construction admits
twisted self-duality, which includes Maxwell theory in four dimensions.
Secondly, our non-Abelian construction uses ordinary Lie-algebra-valued
Chern--Simons connections in three dimensions. We call the resulting
two-dimensional boundary action \emph{Sen-type}, as it has an independent
self-dual flux, a relative group field and a decoupled shadow sector. Its
Hamiltonian splits into two commuting chiral WZW sectors with opposite
signs, each carrying a non-Abelian current algebra, and the construction
gives also a non-Abelian potential--flux action. In six dimensions the
M5-brane proposals of~\cite{Lambert:2019diy,Gustavsson:2020ugb} adapt
Sen's prescription to higher-form gauge fields with self-dual three-form
flux.\footnote{In~\cite{Gustavsson:2020ugb} the variation of the
non-Abelian three-form is specified directly. For a six-dimensional
higher gauge theory with a different implementation of self-duality,
see~\cite{Rist:2020uaa}.}
Our three-dimensional reduction has a natural description in terms of a
Manin pair in the boundary-Hamiltonian framework
of~\cite{Severa:2016prq}. Namely the doubled Lie algebra carries
a split invariant pairing, its diagonal is Lagrangian and the diagonal
quotient supplies the relative group field.

The paper is organized as follows. In section~\ref{sec:doubled-cs} we
review the gauge-invariant edge completion, introduce the doubled theory
and describe its Manin pair. Section~\ref{sec:sen-from-dcs} derives Sen's
action, and section~\ref{sec:potential-flux} derives the potential--flux
action. Section~\ref{sec:curved-boundary} extends both to curved boundary
metrics. We treat Abelian twisted self-duality in
section~\ref{sec:twisted-self-duality} and the non-Abelian construction in
section~\ref{sec:dcs-nonabelian}. We conclude in
section~\ref{sec:conclusions}. Further form conventions are collected in
appendix~\ref{app:conventions}, and appendix~\ref{app:na-canonical}
contains the canonical analysis of the non-Abelian reduction.

\subsubsection*{Notations and conventions}
We take $M$ to be an oriented contractible manifold of dimension $2r+1$
with Lorentzian boundary $\iota:\partial M\hookrightarrow M$. We set
$r=2n+1$ except in section~\ref{sec:twisted-self-duality}, where $r$ may
have either parity.
If $M$ were compact, $\partial M$ would be an even-dimensional homology
sphere with Euler characteristic $2$, and would admit no Lorentzian
metric. We therefore consider non-compact $M$, such as
$\mathbb R_{\geq0}\times\mathbb R^{1,2r-1}$ with suitable falloff
conditions, or, for $r=1$, the solid cylinder
$\mathbb R_t\times D^2$. Flat bulk fields have trivial holonomy.
The reduced boundary fields are restricted to the periods and monodromies
inherited from these bulk fields; the local boundary equations alone do
not impose this restriction. In particular, winding sectors of the
chiral boson on $S^1$ are excluded. We discuss the general global problem
in section~\ref{sec:conclusions}.

In the Abelian theory, the bulk fields $A_i$, the fluxes $\cQ,\cF,\Sigma$
and the gauge parameter $h$ have degree $r$. The boundary field $B$ and the edge potentials $C_i$ have degree $r-1$. The two copies are labeled by $i=1,2$; we suppress this index when discussing a single factor. In section~\ref{sec:dcs-nonabelian}, $r=1$
and both the relative field $\mathsf B$ and the potential $U_1$ are group-valued, with $U_1=e^{C_1}$
in a local exponential chart. We denote the Chern--Simons coefficient by $k>0$,
reserving $n$ for the dimension. The overall normalization of the invariant
pairing is absorbed into $k$; its relation to an integer quantum level
requires an integral normalization of that pairing. Except in
sections~\ref{sec:curved-boundary} and~\ref{sec:twisted-self-duality},
the boundary metric is flat and Lorentzian, with
$\star^2=1$ on $r$-forms and chiral projectors
$\Pp=\frac12(1+\star)$, $\Pm=\frac12(1-\star)$.

For curved backgrounds, $g$ denotes the physical metric and $\widehat g$
the reference metric, with $\hstar:=\star_{\widehat g}$. The two Hodge operators act on the same
space of middle-degree forms. We call the $+1$ and $-1$ eigenforms of
$\star_g$ $g$-self-dual and $g$-anti-self-dual, respectively, and use
the same terminology with $\widehat g$ for the eigenspaces of $\hstar$. The map $\cM$ of section~\ref{sec:two-metric}
assigns to a $\widehat g$-self-dual form $F$ a $\widehat g$-anti-self-dual
form $\cM(F)$ such that $F-\cM(F)$ is $g$-self-dual,
\begin{equation}
 F=\hstar F,
 \qquad
 F-\cM(F)=\star_g\bigl(F-\cM(F)\bigr).
 \label{eq:intro-two-metric-self-duality}
\end{equation}
In particular, $\cQ$ is $\widehat g$-self-dual off-shell and the physical
flux $\cQ-\cM(\cQ)$ is $g$-self-dual. Sen's original choice is
$\widehat g=\eta$, so that $\hstar=\star_\eta$.\footnote{The term
\emph{pseudoform} in~\cite{Andriolo:2020ykk} refers to the transformation
law when the reference metric is held fixed. Under an orientation-preserving diffeomorphism
that pulls back both metrics, each Hodge operator is natural with respect to
pullback~\cite{Hull:2023dgp}.} Further sign and form
conventions appear in appendix~\ref{app:conventions}.

\section{Doubled Chern--Simons theory}
\label{sec:doubled-cs}

In this section we set up the bulk theory from which Sen's action will be derived.  We review the Abelian higher-form edge completion of~\cite{Arvanitakis:2022bnr}, which describes a chiral $2n$-form on $\partial M$ with self-dual $(2n+1)$-form field strength.  Sen's formulation contains in addition a decoupled shadow sector, and we reproduce it by taking two copies of the completed theory with opposite signs.  Lastly we rewrite the doubled theory in the language of~\cite{Severa:2016prq}, which prepares the ground for the non-Abelian generalization of section~\ref{sec:dcs-nonabelian}.

\subsection{Edge completion}
\label{sec:edge-completion}

Let $A\in\Om^r(M)$ be an Abelian higher-form Chern--Simons field with gauge transformations $\delta_\lambda A=\d\lambda$, $\lambda\in\Om^{r-1}(M)$.  On a manifold with boundary the ordinary Chern--Simons action $k\int_M A\wedge\d A$ is not gauge invariant, as it changes by the boundary term $k\int_{\partial M}\pull\lambda\wedge\d a$, where $a:=\pull A$.  We introduce a boundary Stueckelberg field $C\in\Om^{r-1}(\partial M)$ which compensates the boundary value of the gauge transformation,
\begin{equation}
  \delta_\lambda A=\d\lambda,
  \qquad
  \delta_\lambda C=-\pull\lambda,
  \label{eq:single-gauge}
\end{equation}
and build the action entirely out of gauge-invariant combinations of $A$ and $C$.  This permits unrestricted boundary variations. Once the boundary term is chosen, these variations give the boundary equation of motion.

Since $C$ lives only on the boundary, we first extend it into the bulk: choose any $\widehat C\in\Om^{r-1}(M)$ with $\pull\widehat C=C$ and define the completed field and its boundary value,
\begin{equation}
  \mathbbup{A}:=A+\d\widehat C,
  \qquad
  \mathbb{a}:=\pull\mathbbup{A}=a+\d C.
  \label{eq:completed-A}
\end{equation}
The boundary field $\mathbb{a}$ is invariant under~\eqref{eq:single-gauge}, and so is $\mathbbup{A}$ if the extension is taken to transform as $\delta_\lambda\widehat C=-\lambda$.  Any other choice changes $\mathbbup{A}$ by $\d\zeta$ with $\pull\zeta=0$, which, as shown below, the action does not see.

We consider local actions quadratic in the completed field, with constant coefficients and at most one exterior derivative acting on $\mathbbup A$ or its boundary trace. The available geometric data are the orientation and the boundary metric.  We require the bulk to be topological, so the only bulk top form built from $\mathbbup{A}$ is the Chern--Simons density $\mathbbup{A}\wedge\d\mathbbup{A}$.  On the boundary, $\mathbb{a}$ has middle degree $r$.  The product $\mathbb{a}\wedge\d\mathbb{a}$ therefore has degree $2r+1>\dim\partial M$ and cannot appear, while $\mathbb{a}\wedge\mathbb{a}=0$ by~\eqref{eq:r-r-sign}.  The only remaining invariant is $\mathbb{a}\wedge\star\mathbb{a}$, which requires the boundary metric.  We are thus led to
\begin{equation}
  I_\beta[\mathbbup{A}]
  =k\int_M\mathbbup{A}\wedge\d\mathbbup{A}
  +\beta\int_{\partial M}\mathbb{a}\wedge\star\mathbb{a}.
  \label{eq:completed-action-beta}
\end{equation}
The bulk term is the ordinary Chern--Simons action of the invariant field, while the boundary term is the only place where the metric enters.  Gauge invariance allows every value of $\beta$.

Firstly, the extension $\widehat C$ is an auxiliary choice and we have to check that the action does not depend on it.  Under $\widehat C\to\widehat C+\zeta$ with $\pull\zeta=0$, one has $\mathbbup{A}\to\mathbbup{A}+\d\zeta$ while $\mathbb{a}$ is unchanged, so only the bulk term varies:
\begin{equation}
  \delta_\zeta I_\beta
  =k\int_M\d\zeta\wedge\d\mathbbup{A}
  =k\int_M\d(\zeta\wedge\d\mathbbup{A})
  =k\int_{\partial M}\pull\zeta\wedge\d\mathbb{a}
  =0.
  \label{eq:extension-independence}
\end{equation}
The second term in the Leibniz rule vanishes since $\d^2\mathbbup A=0$.  The action is therefore extension independent for any value of $\beta$.

Secondly, we vary $I_\beta$.  Integrating the bulk term by parts with~\eqref{eq:bulk-pointwise} produces the boundary term $k\int_{\partial M}\delta\mathbb{a}\wedge\mathbb{a}$, while the Hodge term gives $2\beta\int_{\partial M}\delta\mathbb{a}\wedge\star\mathbb{a}$ by~\eqref{eq:wedge-star-symmetry}.  Hence
\begin{equation}
  \delta I_\beta
  =2k\int_M\delta\mathbbup{A}\wedge\d\mathbbup{A}
  +k\int_{\partial M}\delta\mathbb{a}\wedge(1+c\star)\mathbb{a},
  \qquad
  c:=\frac{2\beta}{k}.
  \label{eq:variation-beta}
\end{equation}
For unrestricted boundary variations, the boundary equation is $(1+c\star)\mathbb{a}=0$.  Since $\star^2=1$, we have $(1-c\star)(1+c\star)=1-c^2$.  For $c^2\neq1$ the operator $1+c\star$ is therefore invertible, and the boundary equation forces $\mathbb{a}=0$, i.e.\ there are no edge modes.  Only for $\beta=\mp k/2$ does $1+c\star$ become twice a chiral projector, $2\Pm$ or $2\Pp$, and the sign selects the chirality.  We choose $\beta=-k/2$ and define
\begin{equation}
  I[\mathbbup{A}]
  :=k\int_M\mathbbup{A}\wedge\d\mathbbup{A}
  -\frac{k}{2}\int_{\partial M}\mathbb{a}\wedge\star\mathbb{a}.
  \label{eq:completed-action}
\end{equation}
This is the Abelian higher-form edge completion of~\cite[sec.~IV]{Arvanitakis:2022bnr}.  The appearance of chiral edge modes on the boundary of Chern--Simons theory goes back to~\cite{Witten:1988hf,Elitzur:1989nr,Moore:1989yh}.  The equations of motion of~\eqref{eq:completed-action} are
\begin{equation}
  \d\mathbbup{A}=0,
  \qquad
  (1-\star)\mathbb{a}=0.
  \label{eq:single-eom}
\end{equation}
The bulk equation is telling us that $\mathbbup A$ is flat, so there are no local bulk degrees of freedom.  The boundary equation states that the completed boundary field is self-dual.  A single completed Chern--Simons theory thus describes a chiral $(r-1)$-form on $\partial M$ with self-dual $r$-form field strength, with the chirality fixed by the sign of the boundary term.  Expanding~\eqref{eq:completed-action} and using $\int_M\d\widehat C\wedge\d A=\int_{\partial M}a\wedge\d C$ one arrives at the form of the edge completion in~\cite{Arvanitakis:2022bnr}, which involves only the boundary field $C$,
\begin{equation}
  I[A,C]
  =k\int_M A\wedge\d A
  +k\int_{\partial M} a\wedge\d C
  -\frac{k}{2}\int_{\partial M}(a+\d C)\wedge\star(a+\d C).
  \label{eq:edge-action-uncompleted}
\end{equation}

\subsection{The doubled theory}
\label{sec:doubled-theory}

Sen's formulation of a chiral form contains, besides the physical chiral field, a free shadow field that decouples from it and enters with the opposite sign.  To reproduce this structure from the bulk we take two copies of the completed theory and give the second one the opposite overall sign.  We label the physical and shadow copies by $i=1,2$, respectively.  Their completed fields are $\mathbbup A_i:=A_i+\d\widehat C_i$, with boundary values $\mathbb a_i:=a_i+\d C_i$, where $a_i:=\pull A_i$ and $\pull\widehat C_i=C_i$.  The doubled action is
\begin{align}
  S_{\mathrm{dbl}}
  ={}&I[\mathbbup A_1]-I[\mathbbup A_2]
  \nonumber\\
  ={}&k\int_M
  \left(
    \mathbbup A_1\wedge\d\mathbbup A_1
    -\mathbbup A_2\wedge\d\mathbbup A_2
  \right)
  -\frac{k}{2}\int_{\partial M}
  \left(
    \mathbb a_1\wedge\star\mathbb a_1
    -\mathbb a_2\wedge\star\mathbb a_2
  \right).
  \label{eq:doubled-expanded}
\end{align}
The two sectors have independent equations of motion and gauge transformations, and their mixed presymplectic form vanishes identically.  The decoupling of the physical and the shadow sector is thus manifest already before any redefinition or reduction.

\subsection{Boundary data and the Manin pair}
\label{sec:severa-abelian}

The doubled theory has a compact description in terms of the boundary data used in~\cite{Severa:2016prq}, which is the form in which it generalizes to non-Abelian gauge groups in section~\ref{sec:dcs-nonabelian}.  Let the fields take values in a vector space $V$ with a non-degenerate symmetric pairing $b$ (the discussion so far is the case $V=\mathbb R$, $b(u,v)=uv$).  The two completed fields combine into a single $r$-form $\mathbbup A_{\mathfrak d}:=(\mathbbup A_1,\mathbbup A_2)$, with boundary value $\mathbb a_{\mathfrak d}=(\mathbb a_1,\mathbb a_2)$, valued in
\begin{equation}
  \mathfrak d=V\oplus V,\qquad
  \eta\bigl((u_1,u_2),(v_1,v_2)\bigr)
  =b(u_1,v_1)-b(u_2,v_2),\qquad
  \mathcal E=\mathbf 1.
  \label{eq:dcs-data}
\end{equation}
Here $\mathcal E$ is the $\eta$-self-adjoint involution specifying the boundary Hamiltonian, in the self-adjoint-involution formulation of~\cite[sec.~VII]{Arvanitakis:2022bnr}.  It is the same operator which defines the $\mathcal E$-models of~\cite{Klimcik:1995dy,Klimcik:2015gba}.  In these terms the doubled action~\eqref{eq:doubled-expanded} reads
\begin{equation}
  S_{\mathrm{dbl}}
  =k\int_M\eta(\mathbbup A_{\mathfrak d}\wedge\d\mathbbup A_{\mathfrak d})
  -\frac{k}{2}\int_{\partial M}\eta(\mathbb a_{\mathfrak d}\wedge\mathcal E\star\mathbb a_{\mathfrak d}).
  \label{eq:doubled-severa}
\end{equation}
The boundary equation~\eqref{eq:single-eom}, applied to both factors, becomes $\star\mathbb a_{\mathfrak d}=\mathcal E\mathbb a_{\mathfrak d}=\mathbb a_{\mathfrak d}$.  The same chirality is therefore imposed on both factors, while $\eta(\,\cdot\,,\mathcal E\,\cdot\,)$ retains the split signature of the doubled completion, i.e.\ the second factor enters with the opposite sign.  The role of $\mathcal E$ as a boundary Hamiltonian is particularly simple to see for $n=0$.  On a contractible spatial slice $X$, the spatial flatness constraint gives $\mathbbup A_{\mathfrak d,X}=\d_X\Phi_{\rm bulk}$. Let $\Phi=\Phi_{\rm bulk}|_{\partial X}$, take boundary coordinates $(t,x)$ and denote $\partial_x$ by a prime.  The doubled action then reduces to a first-order boundary action with the Hamiltonian
\begin{equation}
  H_{\mathcal E}=k\int\d x\,\eta(\Phi',\mathcal E\Phi').
  \label{eq:H-E}
\end{equation}
For $\mathcal E=\mathbf 1$ this Hamiltonian is indefinite.  In particular we do not impose the positivity of $\eta(\,\cdot\,,\mathcal E\,\cdot\,)$ assumed in~\cite[sec.~2.2]{Severa:2016prq} for a sigma-model interpretation. For positive-definite $b$, the second factor is precisely the negative-energy sector.

The diagonal $\mathfrak l:=V_{\mathrm{diag}}=\{(u,u):u\in V\}$ is Lagrangian, $\mathfrak l=\mathfrak l^\perp$ with respect to $\eta$, so $(\mathfrak d,\eta,\mathfrak l)$ is a Manin pair~\cite{Drinfeld:1989st,Klimcik:1995ux}.  This is the structure which defines topological boundary conditions.  Namely on a boundary component without a metric term (which is not present in our setup) requiring the pullback of $\mathbbup A_{\mathfrak d}$ to take values in $\mathfrak l$ cancels the Chern--Simons boundary variation $k\int\eta(\delta\mathbb a_{\mathfrak d}\wedge\mathbb a_{\mathfrak d})$~\cite[sec.~2.3]{Severa:2016prq}.  The mixed variables~\eqref{eq:mixed-definition} used in section~\ref{sec:sen-from-dcs} are adapted to this structure.  With the complement $\mathfrak k:=V\oplus 0$, so that $\mathfrak d=\mathfrak l\oplus\mathfrak k$,
\begin{equation}
  \mathbbup A_{\mathfrak d}
  =(\mathbbup Q-\mathbbup P,\mathbbup Q-\mathbbup P)+(\mathbbup P,0).
  \label{eq:mixed-severa}
\end{equation}
So $\mathbbup P$ is the component along $\mathfrak d/\mathfrak l$.  After the partial reduction its boundary value is $p=\d B$, where $B$ is a $(\mathfrak d/\mathfrak l)$-valued $(r-1)$-form. For $r=1$, $B$ is a coordinate on the quotient by diagonal translations, the Abelian counterpart of $\mathsf B\in L\backslash\mathcal D$ in~\eqref{eq:dcs-quotient}.

The choice $\mathcal E=\mathbf 1$ distinguishes the doubled theory from other topological constructions with the same bulk.  In the free equal-degree case, the sum and difference of the two Chern--Simons fields put the bulk action in BF form. BF theory with boundary interactions was used in~\cite{Evnin:2023ypu} to obtain democratic actions for non-chiral forms.  There the boundary condition imposes opposite chiralities on the two halves, $\mathcal E=\mathrm{diag}(\mathbf 1,-\mathbf 1)$, and $\eta(\,\cdot\,,\mathcal E\,\cdot\,)$ is positive definite for positive-definite $b$, so that the boundary theory describes a single non-chiral field.  With $\mathcal E=\mathbf 1$ both halves carry the same chirality and $\eta(\,\cdot\,,\mathcal E\,\cdot\,)$ has split signature.  One obtains a physical chiral field together with an opposite-sign shadow of the same chirality, which is exactly the field content of Sen's formulation.  This agrees with the analysis of~\cite{Hull:2025bqo}, where Sen's two-dimensional theory, in its two-metric form, is related to two chiral scalars of the same chirality.

\section{Sen's action from the doubled theory}
\label{sec:sen-from-dcs}

The doubled action is a sum of two decoupled theories, each describing a chiral field through the boundary condition~\eqref{eq:single-eom}.  In the flat-space Sen action an independent self-dual flux $\cQ$ couples to the field $B$, and the self-duality of $\d B$ follows from an equation of motion.  In this section we show that the two are related by an exact change of variables followed by a partial reduction.  We first rewrite the doubled action in mixed variables without using any equation of motion (section~\ref{sec:mixed-variables}).  In these variables one of the bulk fields enters linearly and acts as a Lagrange multiplier.  Integrating out its interior components (section~\ref{sec:partial-reduction}) leaves a purely boundary action, which we identify with Sen's action (section~\ref{sec:free-sen}).

\subsection{Mixed variables}
\label{sec:mixed-variables}

We choose new variables adapted to the diagonal subspace $\mathfrak l$ of section~\ref{sec:severa-abelian}: the physical field, and the difference of the two fields.  The mixed fields and their inverse are
\begin{alignat}{2}
  \mathbbup Q&:=\mathbbup A_1,
  &\qquad
  \mathbbup P&:=\mathbbup A_1-\mathbbup A_2,
  \label{eq:mixed-definition}
  \\
  \mathbbup A_1&=\mathbbup Q,
  &\qquad
  \mathbbup A_2&=\mathbbup Q-\mathbbup P,
  \label{eq:mixed-inverse}
\end{alignat}
with boundary pullbacks $p:=\pull\mathbbup P$ and $q:=\pull\mathbbup Q$.  The change of variables is invertible and local, so no information is lost.

In the bulk, substituting~\eqref{eq:mixed-inverse} and then using~\eqref{eq:bulk-pointwise} for $\mathbbup P\wedge\d\mathbbup Q$ gives
\begin{align}
  \mathbbup A_1\wedge\d\mathbbup A_1
  -\mathbbup A_2\wedge\d\mathbbup A_2
  &=
  \mathbbup Q\wedge\d\mathbbup P
  +\mathbbup P\wedge\d\mathbbup Q
  -\mathbbup P\wedge\d\mathbbup P
  \nonumber\\
  &=2\mathbbup Q\wedge\d\mathbbup P
  -\mathbbup P\wedge\d\mathbbup P
  -\d(\mathbbup P\wedge\mathbbup Q).
  \label{eq:bulk-term}
\end{align}
It is useful to note at this point that the bulk terms are linear in $\mathbbup Q$.  In the interior of $M$ the field $\mathbbup Q$ appears only multiplying $\d\mathbbup P$, and the reduction below relies on this fact.  After integration the total derivative contributes $-k\int_{\partial M}p\wedge q$.  The Hodge boundary terms of the two copies combine by~\eqref{eq:wedge-star-symmetry} into
\begin{equation}
  -\frac12q\wedge\star q
  +\frac12(q-p)\wedge\star(q-p)
  =\frac12p\wedge\star p
  -p\wedge\star q.
  \label{eq:hodge-boundary-difference}
\end{equation}
The complete transformed action is therefore
\begin{equation}
  \begin{aligned}
  S_{\mathrm{dbl}}
  ={}&k\int_M
  \left[
    2\mathbbup Q\wedge\d\mathbbup P
    -\mathbbup P\wedge\d\mathbbup P
  \right]
  \\
  &+k\int_{\partial M}
  \left[
    \frac12p\wedge\star p
    -p\wedge(q+\star q)
  \right].
  \end{aligned}
  \label{eq:exact-mixed-action}
\end{equation}
So far we have not used any equation of motion, boundary condition or gauge choice.  The term $-p\wedge q$ is generated by the bulk, whereas $-p\wedge\star q$ comes from the difference of the Hodge polarizations.  A direct variation of~\eqref{eq:exact-mixed-action} gives the bulk equations $\d\mathbbup P=0$, $\d\mathbbup Q-\d\mathbbup P=0$ and the boundary equations $(1-\star)p=0$, $(1-\star)(q-p)=0$, which are exactly the equations of the two decoupled sectors.

In the reduction below we do not impose these boundary equations.  This is due to the fact that imposing $(1-\star)p=0$ before parametrizing $p=\d B$ would replace $\d B\wedge\star\d B$ by its on-shell value $\d B\wedge\d B=0$.  We instead integrate out only the interior multiplier modes of $\mathbbup Q$, keep its boundary value $q$, and recover chirality by varying the reduced action.

\subsection{Partial reduction}
\label{sec:partial-reduction}

Since $\mathbbup Q$ enters the bulk only linearly we can integrate out its interior components.  Its boundary value $q$, however, appears in the boundary terms of~\eqref{eq:exact-mixed-action} and has to be kept.  To separate the two we choose a linear extension map $\ext:\Om^r(\partial M)\to\Om^r(M)$ with $\pull\ext(q)=q$, and decompose
\begin{equation}
  \mathbbup Q=\mathbbup Q_0+\ext(q),
  \qquad
  \pull\mathbbup Q_0=0.
  \label{eq:Q-decomposition}
\end{equation}
With $q$ held fixed, $\mathbbup Q_0$ appears only in $2k\int_M\mathbbup Q_0\wedge\d\mathbbup P$, and arbitrary variations with zero pullback give
\begin{equation}
  \d\mathbbup P=0.
  \label{eq:P-flatness}
\end{equation}
The interior components of $\mathbbup Q$ are thus Lagrange multipliers imposing flatness of $\mathbbup P$.  For a contractible bulk the Poincar\'e lemma gives $\mathbbup P=\d\cB$ with $\cB\in\Om^{r-1}(M)$, defined up to $\cB\to\cB+\d\Lambda$ for $r>1$.  By~\eqref{eq:pullback-d} the boundary value of $\mathbbup P$ is exact,
\begin{equation}
  p=\d B,
  \qquad
  B:=\pull\cB,
  \label{eq:p-dB}
\end{equation}
so $\mathbbup P$ enters the boundary action through $\d B$.  On~\eqref{eq:P-flatness} the bulk integrand of~\eqref{eq:exact-mixed-action} vanishes, leaving the reduced boundary action
\begin{equation}
  S_{\mathrm{red}}[B,q]
  =k\int_{\partial M}
  \left[
    \frac12\d B\wedge\star\d B
    -\d B\wedge(q+\star q)
  \right].
  \label{eq:reduced-Bq-action}
\end{equation}
The action now depends only on boundary fields, namely $B$ and the unconstrained boundary value $q$ of $\mathbbup Q$.  The result does not depend on the choice of the extension map, as two extensions differ by a form with zero pullback and their difference in the action is proportional to $\d\mathbbup P$.

\subsection{The free Sen action}
\label{sec:free-sen}

The reduced action depends on $q$ only through the combination $q+\star q$, which we therefore take as the independent variable,
\begin{equation}
  \cQ:=(1+\star)q,
  \qquad
  \star\cQ=\cQ,
  \label{eq:Qcal-definition}
\end{equation}
where self-duality follows from $\star^2=1$.  The map $q\mapsto(1+\star)q$ is surjective onto self-dual forms, since $q=\frac12\cQ$ maps to $\cQ$, and its kernel is $\Om^r_-(\partial M)$.  The reduced action is thus insensitive to the anti-self-dual part of $q$, and~\eqref{eq:reduced-Bq-action} becomes
\begin{equation}
  S_{\mathrm{Sen}}[B,\cQ]
  =k\int_{\partial M}
  \left[
    \frac12\d B\wedge\star\d B
    -\d B\wedge\cQ
  \right],
  \qquad
  \star\cQ=\cQ.
  \label{eq:Sen-action}
\end{equation}
This is the free flat-background Sen action.  For $k=1$, with $B$ and $\cQ$ identified with Sen's $P$ and $Q$, it coincides with~\cite[eq.~(2.2)]{Sen:2019qit} without the interaction term, and with~\cite[eq.~(2.1)]{Chakrabarti:2025szy} without the source (see also~\cite{Sen:2015nph}).  The self-dual flux $\cQ$ is, up to a factor of two, the self-dual projection of the boundary value of the physical Chern--Simons field $\mathbbup A_1$.  The difference $\mathbbup A_1-\mathbbup A_2$ pulls back to $\d B$.

As a check let us recover the expected chiral dynamics from the reduced action.  The variation of $\cQ$ is constrained to be self-dual and $\delta_{\cQ}S_{\mathrm{Sen}}=-k\int_{\partial M}\d B\wedge\delta\cQ$.  The non-degeneracy of the pairing between opposite chiralities then gives $\Pm\d B=0$, i.e.
\begin{equation}
  \d B=\star\d B.
  \label{eq:B-selfdual}
\end{equation}
Varying $B$ gives $\delta_BS_{\mathrm{Sen}}=-k\int_{\partial M}\delta B\wedge\d(\star\d B-\cQ)$, and together with~\eqref{eq:B-selfdual} and $\d^2B=0$,
\begin{equation}
  \d(\star\d B-\cQ)=0
  \quad\Longrightarrow\quad
  \d\cQ=0.
  \label{eq:Qcal-closed}
\end{equation}
In addition to the physical flux $\cQ=(1+\star)q$, there is a second self-dual flux,
\[
  \mathcal H_{\mathrm s}:=(1+\star)\d B-\cQ,
  \qquad \star\mathcal H_{\mathrm s}=\mathcal H_{\mathrm s}.
\]
The $B$ equation in~\eqref{eq:Qcal-closed} gives $\d\mathcal H_{\mathrm s}=0$.
On solutions of the original doubled theory, $q=\mathbb a_1$ and
$\d B=\mathbb a_1-\mathbb a_2$, with $\star\mathbb a_i=\mathbb a_i$. Hence
\[
 \boxed{\quad \cQ=2\mathbb a_1,\qquad
 \mathcal H_{\mathrm s}=-2\mathbb a_2,\qquad
 2\d B=\cQ+\mathcal H_{\mathrm s}.\quad}
\]
The physical degrees of freedom are carried by $\cQ$. Once $\cQ$ is specified, the independent data in $B$ determine the shadow flux through $\mathcal H_{\mathrm s}=2\d B-\cQ$ on-shell, in agreement with~\cite[eq.~(2.4)]{Chakrabarti:2025szy} at zero source.

Conversely, given a local solution $(B,\cQ)$ of~\eqref{eq:B-selfdual}--\eqref{eq:Qcal-closed}, set $\mathbb a_1=\cQ/2$ and $\mathbb a_2=\cQ/2-\d B$. Both forms are closed and self-dual. On a contractible boundary patch they have primitives, which one may extend into a collar neighbourhood and differentiate to obtain flat bulk representatives. A lift over all of $M$ must respect the periods inherited from the filling.

\section{The potential--flux action}
\label{sec:potential-flux}

In Sen's action~\eqref{eq:Sen-action} the self-dual flux $\cQ$ is an independent field.  The doubled Chern--Simons theory, however, carries more structure.  The boundary value $q$ is built from the pullback of the bulk gauge field and the Stueckelberg field, and keeping track of this split expresses the physical flux $\cQ$ in terms of the edge potential $C_1$ and a self-dual form $\Sigma$.  The result is the potential--flux action of~\cite{Chakrabarti:2025szy}.  The split of $q$ inherits a shift symmetry from the first edge field, and the $h$-gauge transformations are a particular parametrization of this shift. The gauge choices then give either Sen's action or a description in terms of potentials only.

\subsection{Resolving the boundary flux}

The mixed field $\mathbbup Q$ is the first completed Chern--Simons field, $\mathbbup Q=\mathbbup A_1=A_1+\d\widehat C_1$, so its boundary value splits as $q=a_1+\d C_1$ with $a_1:=\pull A_1$.  The two pieces play different roles.  The exact piece $\d C_1$ is carried by a boundary potential, while $a_1$ enters the reduced action~\eqref{eq:reduced-Bq-action} only through its self-dual projection.  Collecting the latter into the self-dual form $\Sigma:=-(1+\star)a_1$ the flux becomes
\begin{equation}
  \cQ=(1+\star)(a_1+\d C_1)=\d C_1+\star\d C_1-\Sigma=:\cF,
  \qquad
  \star\Sigma=\Sigma.
  \label{eq:F-parent}
\end{equation}
The field strength $\cF$ is self-dual off-shell.  The map $a_1\mapsto\Sigma$ is surjective onto self-dual $r$-forms, and its kernel, the anti-self-dual part of $a_1$, does not enter the reduced action.  Treating $\Sigma$ as an independent self-dual field is therefore an exact local reparametrization, and substitution into~\eqref{eq:reduced-Bq-action} gives the free flat-space potential--flux action~\cite{Chakrabarti:2025szy}
\begin{equation}
  S_{\mathrm{pf}}[B,C_1,\Sigma]
  =k\int_{\partial M}
  \left[
    \frac12\d B\wedge\star\d B
    -\d B\wedge\cF
  \right].
  \label{eq:new-parent-action}
\end{equation}
For $k=1$ this is~\cite[eqs.~(2.7)--(2.8)]{Chakrabarti:2025szy} in the free, source-free theory, with our $C_1$ corresponding to their $A$.

This action propagates the same physical content as Sen's action.  Indeed varying $B$, $\Sigma$ and $C_1$ one obtains
\begin{equation}
  \d(\star\d B-\cF)=0,
  \qquad
  \d B=\star\d B,
  \qquad
  \d(\star\d B-\d B)=0.
  \label{eq:parent-eom}
\end{equation}
The $\Sigma$ equation follows from the constrained variation of a self-dual field, as for~\eqref{eq:B-selfdual}, and the $C_1$ equation is its exterior derivative, as expected from the redundancy discussed below.  Combining the first two equations gives $\d\cF=0$, so the physical field strength is closed on-shell and self-dual off-shell.

\subsection{Gauge symmetries and gauge choices}

For $r>1$ the ordinary form gauge transformations are $B\to B+\d\Lambda_B$ and $C_1\to C_1+\d\Lambda_C$, with $(r-2)$-form parameters. These transformations are reducible when $r\geq 3$, since $\Lambda\to\Lambda+\d\chi$ leaves $\d\Lambda$ unchanged. For $r=1$ the scalar fields admit constant shifts.

The full shift of $C_1$ follows from the first edge transformation~\eqref{eq:single-gauge}. Writing $\lambda=-\pull\lambda_{\rm bulk}$ gives $\delta a_1=-\d\lambda$, $\delta C_1=\lambda$ and hence $\delta q=0$. Since $\Sigma=-(1+\star)a_1$, the induced transformation is
\begin{equation}
  C_1\longrightarrow C_1+\lambda,
  \qquad
  \Sigma\longrightarrow\Sigma+(1+\star)\d\lambda,
  \qquad
  \lambda\in\Om^{r-1}(\partial M),
  \label{eq:finite-redundancy}
\end{equation}
with $B$ fixed. The exact shifts of $C_1$ for $r>1$, and its constant shifts for $r=1$, are included here. Equation~\eqref{eq:finite-redundancy} is the Abelian counterpart of~\eqref{eq:dcs-redundancy} in section~\ref{sec:dcs-nonabelian}. Choosing $\lambda=\dadj h$ for a self-dual $r$-form $h$ and using~\eqref{eq:key-hodge-identity} gives the $h$-gauge symmetry
\begin{equation}
  \delta_h C_1=\dadj h,
  \qquad
  \delta_h\Sigma=\Delta h,
  \qquad
  \star h=h,
  \label{eq:h-gauge}
\end{equation}
under which $B$ is inert.  The shift of $\Sigma$ is self-dual, as it must be, since $\Delta h=(1+\star)\d\dadj h$.

The redundancy can be used to eliminate either $C_1$ or $\Sigma$.  The gauge $C_1=0$ gives $\cF=-\Sigma$, and~\eqref{eq:new-parent-action} returns the Sen action~\eqref{eq:Sen-action} with $\cQ=-\Sigma$.  In the locally accessible gauge $\Sigma=0$ the flux is $\cF=(1+\star)\d C_1$. Define the shifted potential $B_{\mathrm s}:=B-C_1$. Substituting $B=B_{\mathrm s}+C_1$ in~\eqref{eq:new-parent-action}, the mixed kinetic terms cancel and $\d C_1\wedge\d C_1=0$ by odd degree. This gives
\begin{equation}
 \begin{aligned}
 S_{\mathrm{pf}}[B_{\mathrm s}+C_1,C_1,0]
   &=k\int_{\partial M}\left[
       \tfrac12\d B_{\mathrm s}\wedge\star\d B_{\mathrm s}
      -\tfrac12\d C_1\wedge\star\d C_1-\d B_{\mathrm s}\wedge\d C_1\right]\\
   &\simeq k\int_{\partial M}\left[
       \tfrac12\d B_{\mathrm s}\wedge\star\d B_{\mathrm s}
      -\tfrac12\d C_1\wedge\star\d C_1\right].
 \end{aligned}
 \label{eq:flat-decoupled-potential-action}
\end{equation}
For globally defined potentials, $\d B_{\mathrm s}\wedge\d C_1=\d(B_{\mathrm s}\wedge\d C_1)$. The symbol $\simeq$ denotes equality up to this boundary total derivative under the assumed endpoint and falloff conditions.

The gauge $\Sigma=0$ has to be imposed with some care, however.  Since the redundancy~\eqref{eq:finite-redundancy} acts on $\Sigma$, fixing $\Sigma=0$ in the action discards the $\Sigma$ equation $\d B=\star\d B$ of~\eqref{eq:parent-eom}, and only its exterior derivative survives as the $C_1$ equation.  Taken on its own~\eqref{eq:flat-decoupled-potential-action} describes two non-chiral fields of opposite sign.  To retain the content of the potential--flux action it has to be supplemented by the lost chirality condition, which in the redefined variables reads
\begin{equation}
  (1-\star)\d(B_{\mathrm s}+C_1)=0,
  \label{eq:flat-potential-constraint}
\end{equation}
and by the residual gauge symmetry that preserves $\Sigma=0$, namely~\eqref{eq:finite-redundancy} with $(1+\star)\d\lambda=0$.  In the redefined variables it acts as
\begin{equation}
  C_1\longrightarrow C_1+\lambda,
  \qquad
  B_{\mathrm s}\longrightarrow B_{\mathrm s}-\lambda,
  \qquad
  \star\d\lambda=-\d\lambda,
  \label{eq:flat-potential-residual}
\end{equation}
which leaves~\eqref{eq:flat-potential-constraint} invariant. The decoupled kinetic terms in~\eqref{eq:flat-decoupled-potential-action} change by the total derivative $k\int_{\partial M}(\d B_{\mathrm s}+\d C_1)\wedge\d\lambda$. The constraint fixes $\Pm\d B_{\mathrm s}=-\Pm\d C_1$. On-shell $\d\Pm\d C_1=0$ by the wave equation, so a residual shift with $\d\lambda=-\Pm\d C_1$ removes both anti-self-dual parts locally. In this gauge $C_1$ is the potential for the physical sector and the shifted field $B_{\mathrm s}$ is the shadow potential. The two fluxes are
\[
 \cQ=2\Pp\d C_1,\qquad \mathcal H_{\mathrm s}=2\Pp\d B_{\mathrm s}.
\]
The two sectors are thus decoupled at the level of the action, but the action has to be taken together with~\eqref{eq:flat-potential-constraint} and~\eqref{eq:flat-potential-residual}.  These are the Abelian counterparts of the constraint and identification~\eqref{eq:dcs-constraint} of the non-Abelian potential-only description.

\section{Curved boundary metrics}
\label{sec:curved-boundary}

We now relax the flatness assumption on the boundary metric.  The bulk $M$ stays the same, while the boundary $\partial M$ is allowed to carry two Lorentzian metrics.  In the two-metric extension of Sen's formulation the off-shell constraint on the independent flux uses the reference metric, and the physical metric enters through a linear map $\cM$~\cite{Sen:2019qit,Hull:2023dgp}.  Our strategy follows the flat case.  We first construct a single completed Chern--Simons theory whose boundary condition is self-duality with respect to the physical metric.  Then we double it with a copy which sees only the reference metric and reduce as in section~\ref{sec:sen-from-dcs}.  The physical metric is denoted by $g$, with Hodge operator $\star_g$, and the reference, or shadow, metric by $\widehat g$, with Hodge operator $\hstar:=\star_{\widehat g}$.  Both square to one on middle-degree $r$-forms.  The earlier flat analysis is recovered at $g=\widehat g=\eta$, for which $\cM=0$ and $\hstar=\star$. Fixing only $\widehat g=\eta$ retains the coupling to an arbitrary physical metric $g$.

\subsection{Two-metric structure}
\label{sec:two-metric}

The $\widehat g$-chiral projectors $\hPp,\hPm:=\frac12(1\pm\hstar)$ project onto the subspaces $\Om^r_\pm(\partial M,\widehat g)$.  The coupling to the physical metric is encoded in the Hull--Sen map
\begin{equation}
  \cM:\Om^r_+(\partial M,\widehat g)\longrightarrow \Om^r_-(\partial M,\widehat g),
  \qquad
  \cM\hPm=0,
  \label{eq:Hull-Sen-map-domain}
\end{equation}
where the second condition extends it to all $r$-forms.  On a patch where the two-metric graph description exists, the $g$-self-dual forms constitute the graph of $-\cM$ over the $\widehat g$-self-dual subspace~\cite{Sen:2019qit,Hull:2023dgp,Andriolo:2020ykk,Chakrabarti:2026rlw}.  For every $\widehat g$-self-dual $r$-form $F$ the form $m(F):=F-\cM(F)$ is $g$-self-dual, and $\cM$ is symmetric in the middle-dimensional wedge pairing,
\begin{equation}
  \begin{gathered}
    F=\hstar F,\qquad
    F-\cM(F)=\star_g\bigl(F-\cM(F)\bigr),\\
    F_1\wedge\cM(F_2)=F_2\wedge\cM(F_1).
  \end{gathered}
  \label{eq:M-symmetry}
\end{equation}
To see the symmetry, write $w(X,Y):=X\wedge Y$. Since $r$ is odd, $w$ is alternating. For either metric, the self-dual and anti-self-dual subspaces are each isotropic. Indeed, on either eigenspace symmetry of the Hodge pairing gives $w(X,Y)=w(Y,X)$, so $w(X,Y)=0$. Taking $F_i$ to be $\widehat g$-self-dual, the $g$-self-duality of $m(F_i)$ therefore gives
\[
 0=w\bigl(m(F_1),m(F_2)\bigr)
   =-w\bigl(F_1,\cM(F_2)\bigr)+w\bigl(F_2,\cM(F_1)\bigr),
\]
which proves the last identity in~\eqref{eq:M-symmetry}.

If a basis $\Lambda^I_+$ of $g$-self-dual forms is expanded in a local basis $\widehat\lambda^I_\pm$ of $\widehat g$-self-dual and $\widehat g$-anti-self-dual forms, then, wherever $\widehat S$ is invertible,
\begin{equation}
  \Lambda^I_+
  =\widehat S^I{}_{J}\,\widehat\lambda^J_+
  +\widehat A^I{}_{J}\,\widehat\lambda^J_-,
  \qquad
  \cM=-\widehat S^{-1}\widehat A
  \quad\text{on }\Om^r_+(\partial M,\widehat g).
  \label{eq:M-basis-construction}
\end{equation}
At $g=\widehat g$ one has $\widehat A=0$ and hence $\cM=0$.

To write a curved completed action we need a replacement for the boundary Hodge star whose $+1$ eigenspace consists of the $g$-self-dual forms and which defines a symmetric bilinear form, so that the variation works as in the flat case.  Such an operator can be built from $\hstar$ and $\cM$ as
\begin{equation}
  \cG:=\hstar-\cM\circ(1+\hstar),
  \qquad
  \cG\alpha=\alpha_+-\alpha_- -2\cM(\alpha_+),
  \label{eq:G-definition}
\end{equation}
where $\alpha_\pm:=\hPp\alpha,\hPm\alpha$.  Since $\cM$ vanishes on $\widehat g$-anti-self-dual forms, applying $\cG$ twice gives $\cG^2=1$.  Its eigenspaces are
\begin{equation}
  \cG\alpha=\alpha
  \;\Longleftrightarrow\;
  \alpha=\alpha_+-\cM(\alpha_+)=m(\alpha_+),
  \qquad
  \cG\alpha=-\alpha
  \;\Longleftrightarrow\;
  \alpha\in\Om^r_-(\partial M,\widehat g).
  \label{eq:G-plus-eigenspace}
\end{equation}
The $+1$ eigenspace of $\cG$ is therefore precisely the space of $g$-self-dual forms, while the $-1$ eigenspace is the $\widehat g$-anti-self-dual subspace.  The bilinear form $\int_{\partial M}\alpha\wedge \cG(\beta)$ is symmetric.  The $\hstar$ part is symmetric by the analog of~\eqref{eq:wedge-star-symmetry}, and the $\cM$ part is symmetric by~\eqref{eq:M-symmetry}, since only $\hPp\alpha$ and $\hPp\beta$ pair with $\cM$.

\subsection{Curved doubled theory}
\label{sec:curved-doubled}

With $\cG$ in place of $\star$ the flat completed action~\eqref{eq:completed-action} is replaced by
\begin{equation}
  I_\cG[\mathbbup A]
  :=k\int_M\mathbbup A\wedge\d\mathbbup A
  -\frac{k}{2}\int_{\partial M}\mathbb a\wedge \cG(\mathbb a),
  \label{eq:curved-single-CS-action}
\end{equation}
where $\mathbb a:=\pull\mathbbup A$.  This is still independent of the chosen extension of the Stueckelberg field, since the extension dependence sits only in the bulk exact shift and the boundary value $\mathbb a$ is fixed.  Using the symmetry of $\cG$ its variation reads
\begin{equation}
  \delta I_\cG
  =2k\int_M\delta\mathbbup A\wedge\d\mathbbup A
  +k\int_{\partial M}\delta\mathbb a\wedge(1-\cG)(\mathbb a).
  \label{eq:curved-single-variation}
\end{equation}
By~\eqref{eq:G-plus-eigenspace} the boundary equation $(1-\cG)(\mathbb a)=0$ is equivalent to $\mathbb a=m(\hPp\mathbb a)$, i.e.\ $\star_g\mathbb a=\mathbb a$.  The single curved Chern--Simons edge completion thus imposes $g$-self-duality using the splitting defined by $\widehat g$.

The doubled construction uses the physical curved metric in one copy and the reference metric in the shadow sector,
\begin{equation}
  S_{\mathrm{dbl}}^{(g,\widehat g)}
  :=I_\cG[\mathbbup Q]-I_{\hstar}[\mathbbup Q-\mathbbup P],
  \label{eq:curved-doubled-action}
\end{equation}
where $I_{\hstar}$ is~\eqref{eq:curved-single-CS-action} with $\cG$ replaced by $\hstar$, or equivalently the flat action~\eqref{eq:completed-action} with $\star\to\hstar$.  With $p:=\pull\mathbbup P$ and $q:=\pull\mathbbup Q$ as before the bulk part is unchanged from~\eqref{eq:bulk-term} and again contributes $-k\int_{\partial M}p\wedge q$.  Combining it with the two Hodge terms gives the mixed action
\begin{equation}
  \begin{aligned}
  S_{\mathrm{dbl}}^{(g,\widehat g)}
  ={}&k\int_M
  \left[
    2\mathbbup Q\wedge\d\mathbbup P
    -\mathbbup P\wedge\d\mathbbup P
  \right]
  \\
  &+k\int_{\partial M}
  \left[
    \frac12p\wedge\hstar p
    -p\wedge(q+\hstar q)
    +\frac12q\wedge(\hstar-\cG)(q)
  \right].
  \end{aligned}
  \label{eq:curved-mixed-action-expanded}
\end{equation}
By~\eqref{eq:G-definition}, $\hstar-\cG=\cM(1+\hstar)$.  In terms of the $\widehat g$-self-dual boundary flux
\begin{equation}
  \cQ:=(1+\hstar)q,
  \qquad
  \hstar\cQ=\cQ,
  \label{eq:curved-Q-definition}
\end{equation}
and since only the $\widehat g$-self-dual part of $q$ pairs with the $\widehat g$-anti-self-dual form $\cM(\cQ)$, the last term becomes
\begin{equation}
  \frac12 q\wedge(\hstar-\cG)q
  =\frac12 q\wedge\cM(\cQ)
  =\frac14\cQ\wedge\cM(\cQ).
  \label{eq:M-term-quarter}
\end{equation}
Compared with the flat mixed action~\eqref{eq:exact-mixed-action} the only new ingredient is this term, which encodes the coupling to the physical metric.

\subsection{Reduction}
\label{sec:curved-reduction}

The new term depends only on the boundary trace $q$ and is independent of the interior multiplier $\mathbbup Q_0$. As in section~\ref{sec:partial-reduction}, variation of $\mathbbup Q_0$ at fixed $q$ imposes $\d\mathbbup P=0$, so that $\mathbbup P=\d\cB$ and $p=\d B$, and the bulk term vanishes.  Equations~\eqref{eq:curved-mixed-action-expanded}--\eqref{eq:M-term-quarter} then give
\begin{equation}
  S_{\mathrm{Sen}}^{(g,\widehat g)}[B,\cQ]
  =k\int_{\partial M}
  \left[
    \frac12\d B\wedge\hstar\d B
    -\d B\wedge\cQ
    +\frac14\cQ\wedge\cM(\cQ)
  \right],
  \qquad
  \hstar\cQ=\cQ.
  \label{eq:curved-Sen-action}
\end{equation}
This is the two-metric extension~\cite{Hull:2023dgp} of Sen's curved-background action, up to the overall normalization $k$ and the convention that the physical flux is
\begin{equation}
  \cQ_g:=\cQ-\cM(\cQ),
  \qquad
  \star_g\cQ_g=\cQ_g.
  \label{eq:physical-curved-flux}
\end{equation}
With the present sign conventions the constrained variation of the $\widehat g$-self-dual field $\cQ$ and the variation of $B$ give
\begin{equation}
  \d B-\hstar\d B=-\cM(\cQ),
  \qquad
  \d(\hstar\d B-\cQ)=0.
  \label{eq:curved-Sen-eom}
\end{equation}
Combining the two yields
\begin{equation}
  \d\cQ_g=0,
  \qquad
  \d\star_g\cQ_g=0,
  \label{eq:curved-physical-eom}
\end{equation}
while the shadow flux
\begin{equation}
  \mathcal H_{\mathrm s}:=\d B+\hstar\d B-\cQ,
  \qquad
  \hstar\mathcal H_{\mathrm s}=\mathcal H_{\mathrm s},
  \qquad
  \d\mathcal H_{\mathrm s}=0,
  \label{eq:curved-shadow-flux}
\end{equation}
decouples. The first equation of~\eqref{eq:curved-Sen-eom} gives $\mathcal H_{\mathrm s}=2\d B-\cQ_g$. On a lifted solution, $q=\mathbb a_1$ is $g$-self-dual, so $q=m(\hPp q)=\cQ_g/2$. Since $\d B=\mathbb a_1-\mathbb a_2$, the two completed boundary fields obey
\[
  \mathbb a_1=\tfrac12\cQ_g,\qquad
  \mathbb a_2=-\tfrac12\mathcal H_{\mathrm s},\qquad
  (1+\hstar)\mathbb a_1=\cQ .
\]
The physical copy thus supplies the $g$-self-dual flux directly, while the second copy supplies the $\widehat g$-self-dual shadow flux. The coefficient $\frac14$ in~\eqref{eq:curved-Sen-action} is fixed by consistency.  With a coefficient $c$ in its place the same steps show that $\cQ-4c\,\cM(\cQ)$ is closed, and by~\eqref{eq:M-symmetry} requiring this form to be $g$-self-dual for every $\widehat g$-self-dual $\cQ$ fixes $c=\frac14$ whenever $\cM\ne0$.

As in the flat case the boundary value $q=a_1+\d C_1$ can be resolved further.  With the $\widehat g$-self-dual form $\Sigma:=-(1+\hstar)a_1$ the flux~\eqref{eq:curved-Q-definition} becomes, exactly as in~\eqref{eq:F-parent},
\begin{equation}
  \cQ=\cF:=\d C_1+\hstar\d C_1-\Sigma,
  \qquad
  \hstar\Sigma=\Sigma,
  \label{eq:curved-new-fieldstrength}
\end{equation}
and substitution into~\eqref{eq:curved-Sen-action} gives the curved potential--flux action
\begin{equation}
  S_{\mathrm{pf}}^{(g,\widehat g)}[B,C_1,\Sigma]
  =k\int_{\partial M}
  \left[
    \frac12\d B\wedge\hstar\d B
    -\d B\wedge\cF
    +\frac14\cF\wedge\cM(\cF)
  \right].
  \label{eq:curved-new-action}
\end{equation}
This is the two-metric curved extension of the potential--flux action of~\cite{Chakrabarti:2025szy,Chakrabarti:2026rlw}.  Its $h$-gauge symmetry is the $\widehat g$-covariant version of~\eqref{eq:h-gauge}.  With $\widehat\d^{\dagger}:=\hstar\d\hstar$ and $\widehat\Delta:=\d\widehat\d^{\dagger}+\widehat\d^{\dagger}\d$, the identity $(1+\hstar)\d\widehat\d^{\dagger}h=\widehat\Delta h$ holds for $\widehat g$-self-dual $h$ by the same argument as~\eqref{eq:key-hodge-identity}, so
\begin{equation}
  \delta_h C_1=\widehat\d^{\dagger}h,
  \qquad
  \delta_h\Sigma=\widehat\Delta h,
  \qquad
  \hstar h=h
  \label{eq:curved-h-gauge}
\end{equation}
leaves $\cF$ and hence the action invariant.

In the gauge $\Sigma=0$ the field strength reduces to $\cF_{C_1}:=(1+\hstar)\d C_1$. As in the flat theory, define $B_{\mathrm s}:=B-C_1$. Substituting $B=B_{\mathrm s}+C_1$ produces the cross term $-k\int_{\partial M}\d B_{\mathrm s}\wedge\d C_1$. For globally defined potentials its integrand is exact, and with the assumed endpoint conditions we obtain
\begin{equation}
  S_{\mathrm{pf}}^{(g,\widehat g)}[B_{\mathrm s}+C_1,C_1,0]
  \simeq
  k\int_{\partial M}
  \left[
    \frac12\d B_{\mathrm s}\wedge\hstar\d B_{\mathrm s}
    -\frac12\d C_1\wedge\hstar\d C_1
    +\d C_1\wedge\cM(\d C_1)
  \right].
  \label{eq:curved-decoupled-potential-action}
\end{equation}
At $g=\widehat g$ the map $\cM$ vanishes and the action takes the form of~\eqref{eq:flat-decoupled-potential-action} with the common Hodge operator $\hstar$. The flat action is recovered at $g=\widehat g=\eta$.  Here we used $\frac14\cF_{C_1}\wedge\cM(\cF_{C_1})=\hPp\d C_1\wedge\cM(\hPp\d C_1)=\d C_1\wedge\cM(\d C_1)$, since $\cF_{C_1}=2\hPp\d C_1$, $\cM$ annihilates $\widehat g$-anti-self-dual forms, and two $\widehat g$-anti-self-dual forms wedge to zero.  The physical flux satisfies
\begin{equation}
  \d\bigl(\cF_{C_1}-\cM(\cF_{C_1})\bigr)=0,
  \qquad
  \star_g\bigl(\cF_{C_1}-\cM(\cF_{C_1})\bigr)
  =\cF_{C_1}-\cM(\cF_{C_1}).
  \label{eq:curved-potential-physical-eom}
\end{equation}
The closure equation is the $C_1$ Euler--Lagrange equation of~\eqref{eq:curved-decoupled-potential-action}. The $g$-self-duality identity follows off-shell from the graph property~\eqref{eq:M-symmetry}.  As in the flat case, however, fixing $\Sigma=0$ discards the first equation of~\eqref{eq:curved-Sen-eom}, of which only the exterior derivative survives.  In the redefined variables and using $\cM(\cF_{C_1})=2\cM(\d C_1)$ the lost condition reads
\begin{equation}
  (1-\hstar)\d(B_{\mathrm s}+C_1)=-2\cM(\d C_1),
  \label{eq:curved-potential-constraint}
\end{equation}
and it has to be imposed in addition to~\eqref{eq:curved-decoupled-potential-action}.  The residual shifts are $\delta C_1=\lambda$ and $\delta B_{\mathrm s}=-\lambda$, with $\hstar\d\lambda=-\d\lambda$. They fix $B=B_{\mathrm s}+C_1$. They preserve~\eqref{eq:curved-potential-constraint} since $\cM(\d\lambda)=0$, and leave the $\cM$ term in~\eqref{eq:curved-decoupled-potential-action} invariant, since $\d\lambda\wedge\cM(\d C_1)$ is a product of two $\widehat g$-anti-self-dual forms.

\section{Twisted self-duality}
\label{sec:twisted-self-duality}

The same reduction applies to Abelian twisted self-duality.  Here we allow
either parity of $r$, with $\dim M=2r+1$, and retain the local, classical
setting.  Reduced fields are restricted to the periods inherited from the
bulk, and on a boundary with cycles these restrictions come in addition to
the local equations below.  We use $V$-valued forms, where $V$ carries a constant
non-degenerate pairing $b$ and a constant endomorphism $\mathsf J$ such that
\begin{equation}
 \epsilon:=(-1)^{r+1},\qquad
 b(v,u)=\epsilon b(u,v),\qquad
 \mathsf J^2=\epsilon\mathbf1,\qquad
 b(\mathsf Ju,\mathsf Jv)=b(u,v).
 \label{eq:twisted-data}
\end{equation}
Since $\star^2=\epsilon$ on boundary $r$-forms,
$\mathsf T:=\mathsf J\star$ is an involution. The form $b(\cdot,\mathsf J\cdot)$ is symmetric by~\eqref{eq:twisted-data}, and we impose no positivity condition on it. The pairing
$b(\alpha\wedge\beta)$ of middle-degree forms is antisymmetric, whereas
$b(\alpha\wedge\mathsf T\beta)$ is symmetric.  Consequently the
$\mathsf T$ eigenspaces are isotropic and pair non-degenerately with one
another.  For odd $r$, $\mathsf J=\mathbf1$ recovers the preceding
construction. For even $r$ the space $V$ is even-dimensional, $b$ is
symplectic and $\mathsf J^2=-\mathbf1$.  Twisted self-duality~\cite{Bunster:2011qp} already appears in
Sen-type actions~\cite{Chakrabarti:2025szy};
here we give its free Abelian doubled-bulk realization.

The completed single-copy action is
\begin{equation}
 I_{\mathsf T}[\mathbbup A]
 =\epsilon k\int_M b(\mathbbup A\wedge\d\mathbbup A)
 -\frac{k}{2}\int_{\partial M}b(\mathbb a\wedge\mathsf T\mathbb a),
 \qquad \mathbb a=\pull\mathbbup A.
 \label{eq:twisted-completed-action}
\end{equation}
The factor $\epsilon$ is crucial here, as with it the boundary variation is
$k\int_{\partial M}b(\delta\mathbb a\wedge(1-\mathsf T)\mathbb a)$
for either parity.  The equations of motion are thus $\d\mathbbup A=0$ and
$\mathsf T\mathbb a=\mathbb a$.
In $I_{\mathsf T}[\mathbbup Q]-I_{\mathsf T}[\mathbbup Q-\mathbbup P]$,
the identity
\begin{equation}
 b(\mathbbup P\wedge\d\mathbbup Q)
 =b(\mathbbup Q\wedge\d\mathbbup P)
   +(-1)^r\d\,b(\mathbbup P\wedge\mathbbup Q)
 \label{eq:twisted-transgression}
\end{equation}
gives, using $\epsilon(-1)^r=-1$, the mixed bulk term
$\epsilon k\int_M[2b(\mathbbup Q\wedge\d\mathbbup P)
-b(\mathbbup P\wedge\d\mathbbup P)]$ and boundary density
$k[\tfrac12 b(p\wedge\mathsf Tp)
-b(p\wedge(1+\mathsf T)q)]$.
The interior multiplier $\mathbbup Q_0$ imposes $\d\mathbbup P=0$. Thus $\mathbbup P$ is locally exact, and its boundary trace is $p=\d B$. The remaining action is
\begin{equation}
 S_{\mathrm{tw}}[B,\cQ]
 =k\int_{\partial M}
 \left[\frac12b(\d B\wedge\mathsf T\d B)
       -b(\d B\wedge\cQ)\right],
 \qquad
 \cQ=(1+\mathsf T)q,\quad \mathsf T\cQ=\cQ.
 \label{eq:twisted-Sen-action}
\end{equation}
Its equations are
\begin{equation}
 (1-\mathsf T)\d B=0,\qquad
 \d(\mathsf T\d B-\cQ)=0.
 \label{eq:twisted-eom}
\end{equation}
Hence $\cQ$ and
$\mathcal H_{\mathrm s}:=(1+\mathsf T)\d B-\cQ$
are separately closed and twisted self-dual.  On-shell they equal $2\mathbb a_1$ and $-2\mathbb a_2$,
respectively, so the two bulk factors again separate the sectors.
The potential--flux action follows by setting
\begin{equation}
 \cQ=\cF:=(1+\mathsf T)\d C_1-\Sigma,
 \qquad \mathsf T\Sigma=\Sigma,
 \qquad
 \delta_\lambda C_1=\lambda,\quad
 \delta_\lambda\Sigma=(1+\mathsf T)\d\lambda.
 \label{eq:twisted-parent}
\end{equation}

To give a concrete example let us take $r=2$, $V=\mathbb R^2$ and
\begin{equation}
 b_{IJ}=\begin{pmatrix}0&1\\-1&0\end{pmatrix},\qquad
 \mathsf J^I{}_J=\begin{pmatrix}0&-1\\1&0\end{pmatrix},
 \label{eq:twisted-Maxwell-data}
\end{equation}
so that $b\mathsf J=\mathbf1$. Since $\star^2=-1$ on two-forms,
$\mathsf T(F,\star F)=(-\star^2F,\star F)=(F,\star F)$, and every twisted self-dual doublet has this form. Writing $\cQ=(F,\star F)$, closure gives the source-free Maxwell equations $\d F=\d\star F=0$ in the inherited sector, with an independent Maxwell shadow sector.

The two-metric extension follows with
$\widehat{\mathsf T}:=\mathsf J\hstar$ and
$\mathsf T_g:=\mathsf J\star_g$.
On a patch where the $\mathsf T_g$-self-dual subspace is the graph of
$-\cM$ over the $\widehat{\mathsf T}$-self-dual subspace,
extend $\cM$ by zero on the negative eigenspace of $\widehat{\mathsf T}$. With the alternating pairing $w(X,Y)=b(X\wedge Y)$, the isotropy argument of section~\ref{sec:two-metric} gives
$b(F_1\wedge\cM(F_2))=b(F_2\wedge\cM(F_1))$ for $\widehat{\mathsf T}$-self-dual $F_i$.
Then $\cG=\widehat{\mathsf T}-\cM(1+\widehat{\mathsf T})$
repeats section~\ref{sec:curved-boundary} and gives
\begin{equation}
 S_{\mathrm{tw}}^{(g,\widehat g)}
 =k\int_{\partial M}
 \left[\frac12b(\d B\wedge\widehat{\mathsf T}\d B)
       -b(\d B\wedge\cQ)
       +\frac14b(\cQ\wedge\cM(\cQ))\right],
 \quad \widehat{\mathsf T}\cQ=\cQ.
 \label{eq:twisted-curved-action}
\end{equation}
The closed physical flux is $\cQ-\cM(\cQ)$ and satisfies
$\mathsf T_g[\cQ-\cM(\cQ)]=\cQ-\cM(\cQ)$.
The corresponding potential--flux action follows by replacing $\cQ$
with $(1+\widehat{\mathsf T})\d C_1-\Sigma$, where
$\widehat{\mathsf T}\Sigma=\Sigma$.

\section{Non-Abelian Sen-type action}
\label{sec:dcs-nonabelian}

In this section we replace the vector space $V$ of section~\ref{sec:severa-abelian} by a Lie algebra.  To this end we use the boundary-Hamiltonian construction of~\cite{Severa:2016prq}, in the Manin-pair form of section~\ref{sec:severa-abelian}, together with the non-Abelian gauge-invariant edge completion of~\cite{Arvanitakis:2022bnr}.
For a single Lie-algebra-valued $r$-form $\mathbbup A$, the cubic term $b(\mathbbup A\wedge[\mathbbup A,\mathbbup A])$ has degree $3r$. In this ansatz it has the required bulk degree $2r+1$ only for $r=1$. We therefore take $n=0$, with a three-dimensional bulk and a two-dimensional boundary.
Our analysis is local and classical.  The Wess--Zumino terms below are defined with extensions compatible with the bulk, and spatial integration constants and monodromy conditions are those inherited from the bulk fields.  At the quantum level the independence of the exponentiated action from the choice of extension requires in addition $k\int_Z\frac16 b(j\wedge[j,j])\in2\pi\mathbb Z$ for closed three-cycles $Z$. For a compact simply connected simple group with $b$ integrally normalized, this gives the usual level quantization condition.
On the boundary $\mathcal S:=\partial M$ we take
$\d s^2=-\d t^2+\d x^2$,
$\operatorname{vol}_{\mathcal S}=\d t\wedge\d x$ and
$\star\d t=-\d x$, $\star\d x=-\d t$.
We write $\partial_\pm=\partial_t\pm\partial_x$ and
$\omega_+=\d t-\d x$, so $\star\omega_+=\omega_+$. For a one-form
$K=K_t\,\d t+K_x\,\d x$ we use $K_\pm:=K_t\pm K_x$. Then
$(1+\star)K=K_-\omega_+$ and $K=\star K$ precisely when $K_+=0$.

The logic follows the Abelian case, but the reduction is organized differently.  In the Abelian case the bulk action is quadratic and we could integrate out the interior of one field directly.  In the non-Abelian case we instead reduce each completed Chern--Simons factor to a chiral WZW model on the boundary (section~\ref{sec:na-doubled}).  The relative group field $\mathsf B$ provided by the Manin pair and its conjugate momentum give a first-order action. Trading the momentum for an independent self-dual flux gives the non-Abelian Sen-type action (section~\ref{sec:na-sen}). Here ``Sen-type'' refers to the relative field and independent flux together with a decoupled shadow sector of opposite sign. The shadow itself carries a non-Abelian chiral current algebra.  Resolving the flux in terms of a group-valued potential gives the non-Abelian potential--flux action (section~\ref{sec:na-parent}).  At each stage we check that the Abelian limit reproduces the results of sections~\ref{sec:sen-from-dcs} and~\ref{sec:potential-flux}.

\subsection{Doubled non-Abelian theory and chiral WZW sectors}
\label{sec:na-doubled}

For the non-Abelian extension we need a Lie bracket on $V=\mathfrak g$, an
integrating group $G$ and invariance of $b$,
$b([u,v],w)=b(u,[v,w])$. We take
\begin{equation}
 \mathcal D=G\times G,\qquad
 \mathfrak d=\mathfrak g\oplus\mathfrak g,\qquad
 \mathfrak l=\mathfrak g_{\mathrm{diag}},\qquad
 L=G_{\mathrm{diag}},
 \label{eq:dcs-group}
\end{equation}
with componentwise bracket and the same $\eta$ and $\mathcal E$ as
in~\eqref{eq:dcs-data}. The diagonal $\mathfrak l$ is now a Lagrangian subalgebra, so $(\mathfrak d,\eta,\mathfrak l)$ remains a Manin pair.
Writing $\mathbbup A_{\mathfrak d}=(\mathbbup A_1,\mathbbup A_2)$, the doubled action~\eqref{eq:doubled-severa} acquires the cubic Chern--Simons term,
\begin{equation}
 S_{\mathrm{dbl}}
 =k\int_M\left[
 \eta(\mathbbup A_{\mathfrak d}\wedge\d\mathbbup A_{\mathfrak d})
 +\frac13\eta(\mathbbup A_{\mathfrak d}\wedge[\mathbbup A_{\mathfrak d},\mathbbup A_{\mathfrak d}])\right]
 -\frac{k}{2}\int_{\mathcal S}
 \eta(\mathbb a_{\mathfrak d}\wedge\mathcal E\star\mathbb a_{\mathfrak d}),
 \label{eq:dcs-action}
\end{equation}
and the boundary equation is again
$\star\mathbb a_{\mathfrak d}=\mathcal E\mathbb a_{\mathfrak d}=\mathbb a_{\mathfrak d}$.
For each edge dressing $u_i:\mathcal S\to G$, choose a bulk extension
$\widehat u_i:M\to G$ in the inherited sector. The completed connection is
\[
 \mathbbup A_i=A_i^{\widehat u_i}
 =\widehat u_i^{-1}A_i\widehat u_i+\widehat u_i^{-1}\d\widehat u_i,
 \qquad \widehat u_i|_{\mathcal S}=u_i .
\]
It is invariant under $A_i\mapsto A_i^{v_i}$,
$\widehat u_i\mapsto v_i^{-1}\widehat u_i$, as in~\cite[sec.~VI]{Arvanitakis:2022bnr}.
We fix the extension in the local classical construction. Changing it can contribute a Wess--Zumino period.
Write $g_i$ for the boundary value of a primitive of the spatially flat completed connection, determined up to left multiplication by a function of time. The diagonal Manin pair provides the relative coordinate
\begin{equation}
 L\backslash\mathcal D\simeq G,\qquad
 \mathsf B=g_2^{-1}g_1,\qquad
 (g_1,g_2)=(g_2,g_2)(\mathsf B,1).
 \label{eq:dcs-quotient}
\end{equation}

Before we proceed let us recall that in the Abelian case the quotient by common diagonal translations supplies the configuration coordinate $B$, the $\mathfrak d/\mathfrak l$ component of~\eqref{eq:mixed-severa}.  The spatial flatness reduction of~\eqref{eq:doubled-severa} on the dynamical boundary gives, up to endpoint terms, the first-order action
\begin{equation}
 S_{\mathrm{ab},\partial}
 =\int\d t\,\d x\,b(\pi,\partial_+B),
 \qquad
 H=-\int\d x\,b(\pi,B'),
 \label{eq:dcs-abelian}
\end{equation}
where $\pi$ is the momentum conjugate to $B$.  Explicitly, with $\Phi=(\phi,\psi)$ as in~\eqref{eq:H-E}, the relative coordinate and its momentum are
\begin{equation}
 B=\phi-\psi,
 \qquad
 \pi=-k(\phi'+\psi'),
 \qquad
 \phi'=\frac12\Bigl(B'-\frac\pi k\Bigr),
 \quad
 \psi'=-\frac12\Bigl(B'+\frac\pi k\Bigr),
 \label{eq:dcs-abelian-pi}
\end{equation}
so the momentum is supplied by the sum of the two currents. On a spatial circle, periodic single-valued $\phi,\psi$ give $\oint\pi\,\d x=0$. At fixed $B$ their variations obey $\delta\phi=\delta\psi=\epsilon$, hence $\delta\pi=-2k\partial_x\epsilon$. Varying~\eqref{eq:dcs-abelian} and integrating by parts around the circle then gives $\partial_x\partial_+B=0$. The remaining function $\partial_+B=c(t)$ can be removed by shifting $B$ by a function of time, since the change in the action is proportional to $\oint\pi\,\d x$. In the non-Abelian case $B$ is replaced by $\mathsf B$.

Before we carry out the reduction in the non-Abelian case let us fix the notation.  Brackets of algebra-valued forms include the exterior product, so that for one-forms $[\alpha,\beta]=[\alpha_\mu,\beta_\nu]\,\d x^\mu\wedge\d x^\nu$, and $b(\alpha\wedge\beta)$ contracts the internal indices.  For a group-valued field $g$ on $\mathcal S$ we write
\begin{equation}
 j:=g^{-1}\d g,
 \qquad
 \d j=-\frac12[j,j],
 \label{eq:dcs-mc}
\end{equation}
where the second equation is the Maurer--Cartan identity.  The Wess--Zumino term is
\begin{equation}
 \mathcal W[g]=\frac16\int_{Y_g}b(j\wedge[j,j]),
 \qquad \partial Y_g=\mathcal S,
 \label{eq:dcs-wz}
\end{equation}
defined using a compatible extension of $g$ to a three-manifold $Y_g$.

After solving the spatial flatness constraint each completed Chern--Simons factor of~\eqref{eq:dcs-action} reduces to the chiral WZW functional (see~\cite[sec.~VI]{Arvanitakis:2022bnr} and also~\cite{Elitzur:1989nr,Sonnenschein:1988ug})
\begin{equation}
 I_\chi[g]=
 -k\int\d t\,\d x\,b(j_x,j_t+j_x)
 -k\mathcal W[g],
 \label{eq:dcs-chiral-single}
\end{equation}
where $g$ is the boundary value of the spatial primitive for that factor.  The derivation in the present conventions is given in appendix~\ref{app:na-reduction}.  The split signature of $\eta$ gives the two factors opposite signs,
\begin{equation}
 S_\partial=I_\chi[g_1]-I_\chi[g_2].
 \label{eq:dcs-chiral}
\end{equation}
Varying $g$ with $\epsilon:=g^{-1}\delta g$ gives $\delta I_\chi=2k\int\d t\,\d x\,b(\epsilon,\partial_+j_x)$, so each sector is chiral,
\begin{equation}
 \partial_+j_{ix}=0,
 \qquad i=1,2.
\end{equation}
The equations for the spatial currents leave a choice of primitive in each sector. By the Maurer--Cartan identity,
\[
  D_{ix}j_{i+}=\partial_+ j_{ix}=0,\qquad
  D_{ix}:=\partial_x+[j_{ix},\,\cdot\,].
\]
Thus $\partial_x(\partial_+g_i\,g_i^{-1})=0$. Write $\partial_+g_i\,g_i^{-1}=\xi_i(t)$. Left multiplication by $\ell_i(t)$ preserves $j_{ix}$. Choosing $\dot\ell_i=-\ell_i\xi_i$ gives $\partial_+(\ell_i g_i)=0$ locally in time. We call these the chiral representatives. The two choices of $\ell_i$ are independent, and each chiral primitive is still defined up to constant left multiplication.

The decoupling of the two sectors holds off-shell.  The time-derivative terms of~\eqref{eq:dcs-chiral-single}, including the Wess--Zumino term, give the presymplectic $2$-form (appendix~\ref{app:na-symplectic})
\begin{equation}
 \Omega_\chi
 =k\int\d x\,b(\epsilon,D_x\epsilon),
 \qquad
 D_x:=\partial_x+[j_x,\,\cdot\,],
 \label{eq:dcs-omega-chi}
\end{equation}
whose null directions are $\epsilon=g^{-1}\xi(t)g$, since $D_x\epsilon=0$. These generate the freedom to choose the spatial primitive. On the quotient, with $\Omega(\delta,X_F)=\delta F$ and $j_u:=b(u,j_x)$ for constant $u\in\mathfrak g$, we obtain the current algebra
\begin{equation}
 \{j_u(x),j_v(y)\}
 =\frac1{2k}\Bigl[
 b(j_x(x),[u,v])\delta(x-y)-b(u,v)\partial_x\delta(x-y)\Bigr].
 \label{eq:dcs-affine}
\end{equation}
The doubled system has $\Omega_{\mathrm{dbl}}=\Omega_\chi[g_1]-\Omega_\chi[g_2]$, so the second sector carries the negative of~\eqref{eq:dcs-affine}, and $\{j_{1u}(x),j_{2v}(y)\}=0$.  The Hamiltonian is
\begin{equation}
 H=k\int\d x\,
 \left[b(j_{1x},j_{1x})-b(j_{2x},j_{2x})\right].
 \label{eq:dcs-hamiltonian}
\end{equation}
For positive-definite $b$ the first sector has positive and the second negative energy.  These are the physical and shadow sectors associated to $\mathbbup A_1$ and $\mathbbup A_2$, respectively.

\subsection{The non-Abelian Sen-type action}
\label{sec:na-sen}

The quotient~\eqref{eq:dcs-quotient} suggests trading $(g_1,g_2)$ for the relative coordinate $\mathsf B=g_2^{-1}g_1$ and $g_2$.  The tool which comes in handy here is the Polyakov--Wiegmann identity~\cite{Polyakov:1983tt,Polyakov:1984et}, which in the normalization~\eqref{eq:dcs-wz} reads
\begin{equation}
 \mathcal W[uv]=\mathcal W[u]+\mathcal W[v]
 -\int_{\mathcal S}b(u^{-1}\d u\wedge\d v\,v^{-1}).
 \label{eq:dcs-pw}
\end{equation}
Define
\begin{equation}
 J:=\mathsf B^{-1}\d\mathsf B,
 \qquad
 \rho:=\operatorname{Ad}_{\mathsf B^{-1}}j_2,
 \qquad
 \operatorname{Ad}_gX:=gXg^{-1}.
 \label{eq:dcs-relative}
\end{equation}
Since $g_1=g_2\mathsf B$,
\begin{equation}
 j_1=\mathsf B^{-1}j_2\mathsf B+\mathsf B^{-1}\d\mathsf B=J+\rho.
\end{equation}
We also introduce the momentum
\begin{equation}
 \pi:=-k(J_x+2\rho_x).
 \label{eq:dcs-momentum}
\end{equation}
Applying~\eqref{eq:dcs-pw} to $g_1=g_2\mathsf B$ gives $\mathcal W[g_1]-\mathcal W[g_2]=\mathcal W[\mathsf B]+\int\d t\,\d x\,[b(J_t,\rho_x)-b(J_x,\rho_t)]$.  In~\eqref{eq:dcs-chiral} the terms containing $\rho_t$ then cancel between the kinetic and Wess--Zumino parts, while those containing $b(\rho_x,J_t)$ add, so that
\begin{equation}
 S_\partial=-k\int\d t\,\d x\,
 b(J_x+2\rho_x,J_t+J_x)-k\mathcal W[\mathsf B].
 \label{eq:dcs-relative-before-pi}
\end{equation}
It is this cancellation which allows for a first-order form without eliminating a propagating current.  In terms of $\pi$ we obtain the first-order action
\begin{equation}
 S_{\mathrm{first}}[\mathsf B,\pi]
 =\int\d t\,\d x\,b(\pi,J_t+J_x)
 -k\mathcal W[\mathsf B],
 \qquad
 H=-\int\d x\,b(\pi,J_x).
 \label{eq:dcs-first}
\end{equation}
As a functional of $g_1,g_2$, Eq.~\eqref{eq:dcs-first} still has $\pi$ given by~\eqref{eq:dcs-momentum}. To see what this entails on the cylinder, take periodic fields that extend over the spatial disc, and variations that vanish at the temporal endpoints. Vary $g_2$ at fixed $\mathsf B$, writing $\epsilon_2=g_2^{-1}\delta g_2$ and $\zeta=\operatorname{Ad}_{\mathsf B^{-1}}\epsilon_2$. Since $\delta j_{2x}=D_{2x}\epsilon_2$ and $j_1=J+\operatorname{Ad}_{\mathsf B^{-1}}j_2$, the induced variation is
\[
  \delta\pi=-2k\operatorname{Ad}_{\mathsf B^{-1}}D_{2x}\epsilon_2
           =-2kD_{1x}\zeta .
\]
In particular $\oint\operatorname{Ad}_{g_1}(\delta\pi)\,\d x=0$, since conjugation by $g_1$ turns $D_{1x}\zeta$ into $\partial_x(\operatorname{Ad}_{g_1}\zeta)$. Using the invariance of $b$ and integrating by parts on the circle, we obtain
\[
 \left.\delta S_\partial\right|_{\delta\mathsf B=0}
 =2k\int\d t\,\d x\,b(\zeta,D_{1x}J_+).
\]
The resulting equation $D_{1x}J_+=0$ leaves a covariantly constant spatial mode. For the two WZW solutions this mode is precisely
\[
 J_+=\operatorname{Ad}_{g_1^{-1}}\bigl(\xi_1(t)-\xi_2(t)\bigr),
\]
as follows by differentiating $\mathsf B=g_2^{-1}g_1$. Choosing the two chiral representatives sets $J_+=0$. A common left multiplication leaves $\mathsf B$ fixed and therefore leaves $J_+$ fixed as well.

We now use~\eqref{eq:dcs-first} as a local first-order action with independent $\pi$. Its momentum equation gives $J_+=0$ directly. On this equation the $\mathsf B$ variation gives $\partial_+\pi=0$ (appendix~\ref{app:na-symplectic}), which also holds for~\eqref{eq:dcs-momentum} on the chiral representatives. To reconstruct the group fields, one first recovers their spatial currents algebraically,
\begin{equation}
 j_{1x}=\frac12\Bigl(J_x-\frac{\pi}{k}\Bigr),
 \qquad
 j_{2x}=-\frac12\operatorname{Ad}_{\mathsf B}\Bigl(J_x+\frac{\pi}{k}\Bigr),
\end{equation}
and then integrates $\partial_x g_2=g_2j_{2x}$ and sets $g_1=g_2\mathsf B$. At each $t$ the integration leaves a common left factor $\ell(t)$ undetermined. Periodicity requires trivial spatial holonomy, and the disc filling also requires extendible loops.  Substituting these into~\eqref{eq:dcs-hamiltonian} reproduces the Hamiltonian in~\eqref{eq:dcs-first}.  Thus $\pi$ is the mechanical momentum of $\mathsf B$ in the local first-order action, with the Wess--Zumino contribution to the symplectic form given in~\eqref{eq:app-relative-omega}. Reconstruction in the bulk sector requires the above restriction and the identification of the primitive integration constants.  It should be noted that the diagonal $L$ is not a gauge symmetry at the dynamical boundary.  Indeed an $x$-dependent common left multiplication $(g_1,g_2)\mapsto(\ell g_1,\ell g_2)$ leaves $\mathsf B$ fixed but shifts $\pi\mapsto\pi-2k\operatorname{Ad}_{g_1^{-1}}(\ell^{-1}\partial_x\ell)$.  In the Abelian case $J=\d B$ and $\mathcal W=0$, and~\eqref{eq:dcs-first} reduces to~\eqref{eq:dcs-abelian}.

The first-order action is not manifestly Lorentz covariant.  To reach a covariant form we trade the momentum $\pi$ for an independent self-dual flux.  Every self-dual one-form is proportional to $\omega_+$, so we set
\begin{equation}
 \cQ:=f\,\omega_+,
 \qquad
 f:=\frac{\pi}{k}+\frac12(J_t-J_x).
 \label{eq:dcs-flux-redefinition}
\end{equation}
At fixed $\mathsf B$ this is an invertible local change of variables $\pi\leftrightarrow\cQ$.  Since $f$ contains $J_t$ it is not a point transformation, and we confirm the equivalence by a Dirac analysis of the resulting action.  The momentum conjugate to $f$ vanishes, its preservation fixes $f$ through a second-class pair of constraints, and the reduced Hamiltonian and symplectic form are those of~\eqref{eq:dcs-first}, including the Wess--Zumino contribution (appendix~\ref{app:na-dirac}).  The change of variables gives the Sen-type action
\begin{equation}
 S_{\mathrm{NA,Sen}}[\mathsf B,\cQ]
 =k\int_{\mathcal S}
 \left[\frac12b(J\wedge\star J)-b(J\wedge\cQ)\right]
 -k\mathcal W[\mathsf B],
 \qquad \star\cQ=\cQ.
 \label{eq:dcs-flux}
\end{equation}
To check this we notice that with $\star\d t=-\d x$ and $\star\d x=-\d t$ one has
\begin{equation}
 b(J\wedge\star J)
 =\bigl[b(J_x,J_x)-b(J_t,J_t)\bigr]\operatorname{vol}_{\mathcal S},
 \qquad
 b(J\wedge\cQ)
 =-b(J_t+J_x,f)\operatorname{vol}_{\mathcal S}.
\end{equation}
Substituting $f$ the quadratic terms in $J$ cancel and the integral in~\eqref{eq:dcs-flux} becomes $\int\d t\,\d x\,b(\pi,J_t+J_x)$, reproducing~\eqref{eq:dcs-first}.

\subsubsection*{Equations of motion}
Varying the self-dual flux $\cQ$ gives, as in the Abelian case~\eqref{eq:B-selfdual},
\begin{equation}
 J=\star J.
 \label{eq:dcs-eom-selfdual}
\end{equation}
Varying $\mathsf B$ gives
\begin{equation}
 D_J(\star J-\cQ)+\frac12[J,J]=0,
 \qquad D_J:=\d+[J,\,\cdot\,].
 \label{eq:dcs-eom}
\end{equation}
On-shell $J$ and $\cQ$ are both proportional to $\omega_+$, and since $\omega_+\wedge\omega_+=0$ all brackets among them vanish, $[J,J]=[J,\cQ]=0$.  The Maurer--Cartan identity~\eqref{eq:dcs-mc} then gives $\d J=0$, and~\eqref{eq:dcs-eom} reduces to
\begin{equation}
 \d\cQ=0.
 \label{eq:dcs-currents}
\end{equation}

\subsubsection*{Shadow flux}
Define
\begin{equation}
 \mathcal H_{\mathrm s}
 :=\operatorname{Ad}_{\mathsf B}\bigl((1+\star)J-\cQ\bigr),
 \qquad
 \star\mathcal H_{\mathrm s}=\mathcal H_{\mathrm s}.
 \label{eq:dcs-shadow}
\end{equation}
For a one-form $X$ we have $\d(\operatorname{Ad}_{\mathsf B}X)=\operatorname{Ad}_{\mathsf B}(D_JX)$.  By the Maurer--Cartan identity $D_JJ=\d J+[J,J]=\frac12[J,J]$, and the $\mathsf B$ equation~\eqref{eq:dcs-eom} then gives
\begin{equation}
 \d\mathcal H_{\mathrm s}
 =\operatorname{Ad}_{\mathsf B}\bigl(D_JJ+D_J(\star J-\cQ)\bigr)
 =\operatorname{Ad}_{\mathsf B}\Bigl(\frac12[J,J]-\frac12[J,J]\Bigr)
 =0.
\end{equation}
The shadow flux is therefore closed by the $\mathsf B$ equation alone, without using $J=\star J$, exactly as in the Abelian case.
The spatial-current formula and~\eqref{eq:dcs-flux-redefinition} give $j_{1x}=J_+/4-f/2$. On the chiral representatives $J_+=0$, so $j_{1x}=-f/2$ and $j_{1t}=-j_{1x}$. It follows that
\begin{equation}
 \cQ=2j_1,
 \qquad
 \mathcal H_{\mathrm s}=-2j_2.
\end{equation}
Conversely, for a solution $(\mathsf B,\cQ)$ the one-form $\cQ/2$ is closed and $[\cQ,\cQ]=0$, so it is flat.  Solving $g_1^{-1}\d g_1=\cQ/2$ locally and setting $g_2:=g_1\mathsf B^{-1}$ gives $g_2^{-1}\d g_2=\operatorname{Ad}_{\mathsf B}(\cQ/2-J)=-\mathcal H_{\mathrm s}/2$, which reconstructs both sectors on a contractible patch. Around the spatial circle the connection $-\tfrac12 f\,\d x$ must have trivial holonomy for $g_1$ to be periodic. If $\mathsf B$ is periodic, $g_2=g_1\mathsf B^{-1}$ is then periodic as well. For example, $\mathsf B=1$ and constant $f$ solve the local equations for every $f\in\mathfrak g$, but a periodic primitive exists only if $\exp(-L_x f/2)=1$ for spatial period $L_x$. In the disc sector the reconstructed loops must also extend over the disc. For classical solutions obeying these restrictions, and up to the residual constant choices of primitive, Eq.~\eqref{eq:dcs-flux} describes the two decoupled non-Abelian chiral sectors of~\eqref{eq:dcs-chiral} in Sen-type variables, with $\cQ$ the closed self-dual physical flux and $\mathcal H_{\mathrm s}$ the closed self-dual shadow flux.

\subsubsection*{Abelian limit}
When the Lie bracket vanishes $\mathsf B=e^B$ gives $J=\d B$ and $\mathcal W=0$.  Then~\eqref{eq:dcs-flux} reduces to the free Sen action~\eqref{eq:Sen-action}, and $\mathcal H_{\mathrm s}$ to the shadow flux $\d B+\star\d B-\cQ$, the flat counterpart of~\eqref{eq:curved-shadow-flux}.

\subsection{The potential--flux action}
\label{sec:na-parent}

We now introduce a group-valued potential $U_1:\mathcal S\to G$ with $\theta:=U_1^{-1}\d U_1$ and an independent self-dual one-form $\Sigma$. The dressing $u_i$ completes the original connection and $g_i$ arises by solving spatial flatness, whereas $U_1$ enters through the following redundant resolution of the flux,
\begin{equation}
 \cQ=\cF:=(1+\star)\theta-\Sigma,
 \qquad \star\Sigma=\Sigma.
 \label{eq:dcs-parent-flux}
\end{equation}
For an Abelian group and $U_1=e^{C_1}$ this is $\cF=\d C_1+\star\d C_1-\Sigma$, as in~\eqref{eq:F-parent}.  Substituting into~\eqref{eq:dcs-flux} defines the non-Abelian potential--flux action
\begin{equation}
 S_{\mathrm{NA,pf}}[\mathsf B,U_1,\Sigma]
 =k\int_{\mathcal S}
 \left[\frac12b(J\wedge\star J)
 -b\bigl(J\wedge((1+\star)\theta-\Sigma)\bigr)\right]
 -k\mathcal W[\mathsf B].
 \label{eq:dcs-parent}
\end{equation}

\subsubsection*{Gauge redundancy}
The action~\eqref{eq:dcs-parent} is invariant under
\begin{equation}
 U_1\mapsto U_1v,\qquad
 \Sigma\mapsto\Sigma+(1+\star)
 \bigl(v^{-1}\theta v+v^{-1}\d v-\theta\bigr),\qquad
 \mathsf B\mapsto\mathsf B,
 \label{eq:dcs-redundancy}
\end{equation}
since $\theta\mapsto v^{-1}\theta v+v^{-1}\d v$ and $\cF$ is fixed. With $v=e^\varepsilon$ the full infinitesimal transformation is
\[
 \delta U_1=U_1\varepsilon,\qquad
 \delta\Sigma=(1+\star)D_\theta\varepsilon,\qquad
 \delta\mathsf B=0,\qquad D_\theta=\d+[\theta,\,\cdot\,].
\]
In a regular exponential chart $U_1=e^{C_1}$ we have $U_1^{-1}\delta U_1=\mathcal J_{C_1}(\delta C_1)$. Choosing $\varepsilon=\mathcal J_{C_1}(\dadj h)$ gives the $h$-parametrization
\begin{equation}
 \delta_h C_1=\dadj h,\qquad
 \delta_h\Sigma=(1+\star)D_\theta
 \mathcal J_{C_1}(\dadj h),\qquad
 \delta_h\mathsf B=0,\qquad \star h=h,
 \label{eq:dcs-h}
\end{equation}
where $\dadj=\star\d\star$ and
\begin{equation}
 \mathcal J_{C_1}(X)=\int_0^1\d s\,e^{-sC_1}Xe^{sC_1}.
\end{equation}
For $h=s\omega_+$, $\d h=-(\partial_+s)\operatorname{vol}_{\mathcal S}$ and $\dadj h=\partial_+s$. Thus one recovers any local $\varepsilon$ in this chart by solving $\partial_+s=\mathcal J_{C_1}^{-1}(\varepsilon)$ along a characteristic. The global range depends on the boundary conditions. This gives the non-Abelian counterpart of~\eqref{eq:h-gauge}.

\subsubsection*{Gauge choices}
The gauge $U_1=1$ gives $\theta=0$ and returns the non-Abelian Sen-type action~\eqref{eq:dcs-flux} with $\cQ=-\Sigma$.

The gauge $\Sigma=0$ is locally accessible.  By~\eqref{eq:dcs-redundancy} it requires a $U_1$ with $(1+\star)U_1^{-1}\d U_1=\cQ$, i.e.\ $\partial_-U_1=U_1f$ for $\cQ=f\omega_+$, which is an ordinary differential equation along each $\partial_-$ characteristic.  This gauge gives the potential-only action
\begin{equation}
 S_{\mathrm{NA,pot}}[\mathsf B,U_1]
 :=S_{\mathrm{NA,pf}}[\mathsf B,U_1,0].
\end{equation}
With $U_2:=U_1\mathsf B^{-1}$ a second application of~\eqref{eq:dcs-pw} yields a difference of two WZW models~\cite{Witten:1983ar} (appendix~\ref{app:na-potential}),
\begin{equation}
 \begin{aligned}
 S_{\mathrm{NA,pot}}[\mathsf B,U_1]
 &=S_{\mathrm{WZW}}[U_1]-S_{\mathrm{WZW}}[U_2],\\
 S_{\mathrm{WZW}}[g]
 &:=-\frac{k}{2}\int_{\mathcal S}
 b(g^{-1}\d g\wedge\star g^{-1}\d g)
 -k\mathcal W[g].
 \end{aligned}
 \label{eq:dcs-potentials}
\end{equation}
Write $\Sigma=\sigma\omega_+$. In the potential--flux action the momentum of $\sigma$ obeys the primary constraint $p_\sigma\approx0$. Its preservation gives the secondary first-class constraint $P\approx0$, where $P$ is the mechanical momentum of $U_1$ (appendix~\ref{app:na-potential}). Under the Legendre map $P=kJ_+$, so the surviving constraint is $J_+=0$, or $J=\star J$, in velocity variables. Imposing this equation after fixing $\sigma=0$, and retaining the residual gauge identification, gives
\begin{equation}
 \partial_+U_1\,U_1^{-1}=\partial_+U_2\,U_2^{-1},\qquad
 (U_1,U_2)\sim(\gamma U_1,\gamma U_2),\qquad \partial_-\gamma=0.
 \label{eq:dcs-constraint}
\end{equation}
Here $\gamma$ is a common residual transformation of the potential fields after fixing $\Sigma=0$. The time-dependent left multiplications used to choose chiral representatives of $g_1,g_2$ act independently on the two spatial primitives. On solutions the WZW equations give $\partial_-K_+=0$ for the common component $K_+:=\partial_+U_1\,U_1^{-1}$, which transforms as $K_+\mapsto(\partial_+\gamma)\gamma^{-1}+\gamma K_+\gamma^{-1}$.  The conditions $\partial_+\gamma=-\gamma K_+$ and $\partial_-\gamma=0$ are therefore compatible, and $K_+$ can locally be set to zero.  This gives $\partial_+U_1=\partial_+U_2=0$ and the dictionary
\begin{equation}
 \mathsf B=U_2^{-1}U_1,\qquad
 \cQ=2U_1^{-1}\d U_1,\qquad
 \mathcal H_{\mathrm s}=-2U_2^{-1}\d U_2.
 \label{eq:dcs-dictionary}
\end{equation}

\subsubsection*{Abelian limit}
When the Lie bracket vanishes $\mathsf B=e^B$ and $U_1=e^{C_1}$ give $J=\d B$, $\theta=\d C_1$ and $\mathcal W=0$.  The non-Abelian potential--flux action~\eqref{eq:dcs-parent} then reduces to its Abelian counterpart~\eqref{eq:new-parent-action}.  The transformation~\eqref{eq:dcs-h} reduces to $\delta_h C_1=\dadj h$ and $\delta_h\Sigma=(1+\star)\d\dadj h=\Delta h$, which is~\eqref{eq:h-gauge} by~\eqref{eq:key-hodge-identity}.  Since $B_{\mathrm s}=B-C_1$, the second potential is $U_2=e^{C_1-B}=e^{-B_{\mathrm s}}$. The equality of currents in~\eqref{eq:dcs-constraint} gives $\partial_+(B_{\mathrm s}+C_1)=0$, and $\gamma=e^\lambda$ shifts $C_1$ by $\lambda$ and $B_{\mathrm s}$ by $-\lambda$, with $\partial_-\lambda=0$. These are precisely~\eqref{eq:flat-potential-constraint} and~\eqref{eq:flat-potential-residual}.  In this limit the kinetic difference in~\eqref{eq:dcs-potentials} gives $\frac{k}{2}\d B\wedge\star\d B-k\,\d B\wedge\star\d C_1$, while the remaining term $-k\,\d B\wedge\d C_1$ is the total derivative discarded in~\eqref{eq:flat-decoupled-potential-action}.  In the non-Abelian theory this term is no longer a total derivative and it is retained exactly by the Polyakov--Wiegmann cross term.

\section{Conclusions and outlook}
\label{sec:conclusions}

We have shown that two Abelian Chern--Simons edge actions of the same chirality and opposite overall signs give Sen's action for a chiral $2n$-form by a local classical reduction, with the chirality fixed by the choice of boundary term. In mixed variables the interior multiplier imposes flatness on the difference of the two completed fields, whose boundary value is $\d B$, while the individual boundary fields yield the physical and the shadow flux. The same reduction gives the potential--flux action, the two-metric coupling of~\cite{Hull:2023dgp} and Abelian twisted self-duality, including Maxwell theory in four dimensions.

For ordinary non-Abelian Chern--Simons theory in three dimensions the diagonal Manin pair supplies the relative group field of the two-dimensional Sen-type action and of the corresponding potential--flux action. The Hamiltonian splits into two chiral WZW Hamiltonians with opposite signs, and the currents of the two sectors Poisson-commute with one another. It is interesting to notice that opposite Chern--Simons levels occur also in ABJM theory~\cite{Aharony:2008ug}, where both gauge factors couple to bifundamental matter. In our setup, however, the two bulk factors are independent. Their common boundary polarization selects the same chirality for both sectors, and reversing the sign of the second action reverses the sign of its Hamiltonian.

There are several directions which we find worth investigating in the future.
\begin{itemize}
\item \emph{Global aspects and quantization.}
For compact fields we order the mixed variables as $(\mathbbup P,\mathbbup Q)$. The map to $(\mathbbup A_1,\mathbbup A_2)$ in~\eqref{eq:mixed-inverse} has determinant $+1$ and preserves the product of two identical integral lattices in the same units. To test the reduction at the quantum level one has to determine which boundary flux and winding classes extend over a chosen filling. It would be interesting to see whether for a torus boundary the sum over those classes, with a specified polarization and prescription for the shadow sector, reproduces the compact chiral-boson partition function of~\cite{Andriolo:2021gen}.
\item \emph{Other Manin pairs.} The construction used a specific Manin pair and $\mathcal E$. It would be interesting to see whether other Lagrangian subalgebras of $\mathfrak d$, for example those of a Drinfeld double, lead to Sen-type formulations of Poisson--Lie T-dual and $\mathcal E$-model chiral theories~\cite{Klimcik:1995dy,Klimcik:2015gba,Severa:2016prq}.
\item \emph{Interactions.}
In the Abelian theory one can replace the quadratic flux coupling in~\eqref{eq:curved-Sen-action} by a local functional $kV[\cQ]$, with $\cQ=(1+\hstar)q$, as for the flux-dependent interactions of~\cite{Sen:2015nph,Sen:2019qit}. This term is independent of the interior multiplier $\mathbbup Q_0$ and depends on the boundary trace $q$ only through its $\widehat g$-self-dual projection. The multiplier equation and the reduction to $(B,\cQ)$ therefore still hold. At fixed metrics, define the $\widehat g$-anti-self-dual form $R$ by
\[
  \delta V=\tfrac12\int_{\partial M}\delta\cQ\wedge R,
  \qquad \hstar R=-R .
\]
The constrained $\cQ$ variation gives $(1-\hstar)\d B=-R$, while the $B$ equation remains $\d(\hstar\d B-\cQ)=0$. Together these imply $\d(\cQ-R)=0$ and $\d\mathcal H_{\mathrm s}=0$, with $\mathcal H_{\mathrm s}=(1+\hstar)\d B-\cQ$. The quadratic coupling gives $R=\cM(\cQ)$. For a prescribed nonlinear constitutive relation it remains an open problem to find a covariant $V$ which realizes it and gives a consistent boundary variational principle. For nonlinear Abelian interactions from topological bulk actions, see~\cite{Evnin:2023ypu}.
\item \emph{Higher dimensions and curved non-Abelian backgrounds.}
For the ordinary Lie-algebra ansatz of section~\ref{sec:dcs-nonabelian}, the cubic term built from three copies of the same $r$-form has degree $3r$. It can enter the $(2r+1)$-dimensional bulk action only for $r=1$. It is however unclear at the moment whether higher gauge data can yield a higher-dimensional analogue. Another open question is how the two-dimensional non-Abelian theory couples to independent physical and reference metrics.
\end{itemize}

\section*{Acknowledgments}
\addcontentsline{toc}{section}{Acknowledgments}
KB and SC acknowledge the financial support by the Czech Science Foundation (GA\v{C}R) grant ``One loop in ten and eleven dimensions'' (GA26-22343S). The work of OH is supported by the Czech Science Foundation GA\v{C}R
through the grant ``On and Off-shell Superspace Representations''
(GA26-23375S), and funded by the Deutsche Forschungsgemeinschaft
(DFG, German Research Foundation) -- Project number 517493862.

\subsubsection*{Statement of AI use}

We acknowledge the use of publicly available models of Claude by Anthropic and ChatGPT by OpenAI exclusively for the purpose of presentation and editing. All scientific ideas, results, and computations are solely due to the authors and we fully bear the responsibility for the results presented in this article.

\appendix

\section{Conventions and form identities}
\label{app:conventions}

\subsubsection*{Forms and signs}  The boundary orientation is chosen so that Stokes' theorem reads $\int_M\d\omega=\int_{\partial M}\pull\omega$, and total derivatives on $\partial M$ are discarded, assuming suitable temporal endpoint and corner conditions.  Pullback commutes with the exterior derivative,
\begin{equation}
  \pull(\d\alpha)=\d(\pull\alpha).
  \label{eq:pullback-d}
\end{equation}
For the untwisted theory, $r$ is odd and graded commutativity gives
\begin{equation}
  \alpha_r\wedge\beta_r=-\beta_r\wedge\alpha_r,
  \qquad
  \alpha_{r+1}\wedge\beta_r=\beta_r\wedge\alpha_{r+1},
  \label{eq:r-r-sign}
\end{equation}
and in particular $\alpha_r\wedge\alpha_r=0$.  Combined with the Leibniz rule $\d(P\wedge Q)=\d P\wedge Q-P\wedge\d Q$ for $r$-forms $P,Q$, the second sign gives
\begin{equation}
  P\wedge\d Q=Q\wedge\d P-\d(P\wedge Q).
  \label{eq:bulk-pointwise}
\end{equation}

\subsubsection*{Hodge star and chirality}  On middle-degree forms of the $(4n+2)$-dimensional Lorentzian boundary, $\star^2=1$, so real self-dual $r$-forms exist.  The projectors $\Pp,\Pm=\frac12(1\pm\star)$ project onto the subspaces $\Om^r_\pm(\partial M)$ of self-dual and anti-self-dual forms.  The wedge--Hodge pairing is symmetric,
\begin{equation}
  \alpha\wedge\star\beta=\beta\wedge\star\alpha.
  \label{eq:wedge-star-symmetry}
\end{equation}
Together with~\eqref{eq:r-r-sign} this gives $\alpha_+\wedge\beta_+=\alpha_+\wedge\star\beta_+=\beta_+\wedge\alpha_+=-\alpha_+\wedge\beta_+$ for self-dual $\alpha_+,\beta_+$, and similarly for anti-self-dual forms.  Both chiral subspaces are therefore isotropic for the wedge pairing, while the pairing between opposite chiralities is non-degenerate.  Hence, if $\int\alpha\wedge\delta\beta_+=0$ for all self-dual $\delta\beta_+$, then $\Pm\alpha=0$.

\subsubsection*{Codifferential}  We use $\dadj:=\star\d\star$ and $\Delta:=\d\dadj+\dadj\d$.  For a self-dual $r$-form $h$, $\dadj h=\star\d h$ and hence $\star\d\dadj h=\star\d\star\d h=\dadj\d h$.  Therefore
\begin{equation}
  (1+\star)\d\dadj h=\Delta h,
  \qquad
  \star h=h,
  \label{eq:key-hodge-identity}
\end{equation}
which is the identity underlying the $h$-gauge symmetry.

\section{Canonical analysis of the non-Abelian reduction}
\label{app:na-canonical}

In this appendix we collect the derivations behind section~\ref{sec:dcs-nonabelian}.  We use the conventions of that section, namely $\mathcal S=\partial M$ with $\operatorname{vol}_{\mathcal S}=\d t\wedge\d x$, $\star\d t=-\d x$, $\star\d x=-\d t$, $j=g^{-1}\d g$, $\d j=-\frac12[j,j]$, and $\mathcal W[g]=\int_{Y_g}H_G$ with $H_G:=\frac16b(j\wedge[j,j])$.  A prime denotes $\partial_x$.  Since $\d H_G=0$, on a contractible chart of $G$ with coordinates $q^m$ we can write $H_G=\d\varpi$, with $\varpi=\frac12\varpi_{mn}(q)\,\d q^m\wedge\d q^n$, and
\begin{equation}
 \mathcal W[g]=\int\d t\,\d x\,\varpi_{mn}(q)\,\dot q^m q'^n.
 \label{eq:app-wz-local}
\end{equation}
This local form is used only to identify canonical momenta.  For $\epsilon:=g^{-1}\delta g$ one has $\delta j=D_j\epsilon$ with $D_j=\d+[j,\,\cdot\,]$, and
\begin{equation}
 \delta\mathcal W[g]=\frac12\int_{\mathcal S}b(\epsilon,[j,j])
 =\int\d t\,\d x\,b(\epsilon,[j_t,j_x]).
 \label{eq:app-wz-variation}
\end{equation}

\subsection{Chiral WZW reduction}
\label{app:na-reduction}

For a connection $A$ let $F_A=\d A+\frac12[A,A]$ and $\operatorname{cs}_b(A)=b(A\wedge\d A)+\frac13b(A\wedge[A,A])$.  Invariance of $b$ gives
\begin{equation}
 \delta\operatorname{cs}_b(A)=2b(\delta A\wedge F_A)-\d\,b(A\wedge\delta A),
 \qquad
 \operatorname{cs}_b(j)=-H_G.
\end{equation}
We foliate $M=\mathbb R_t\times X$ locally and write $\mathbbup A=\mathbbup A_t\,\d t+\mathbbup A_X$.  The component $\mathbbup A_t$ appears without time derivatives, and its interior variation imposes spatial flatness, $F_X:=\d_X\mathbbup A_X+\frac12[\mathbbup A_X,\mathbbup A_X]=0$.  Locally,
\begin{equation}
 \mathbbup A=j-\alpha\,\d t,
 \qquad
 j=g^{-1}\d g,
 \qquad
 \alpha:=j_t-\mathbbup A_t.
\end{equation}
Integrating $\delta\operatorname{cs}_b$ along $j+s\beta$ with $\beta=-\alpha\,\d t$, all bulk corrections vanish, since $F_j=0$ and every other term contains $\d t$ twice.  Only the boundary term $-b(j\wedge\beta)=-b(\alpha,j_x)\operatorname{vol}_{\mathcal S}$ survives.  Together with the metric term of~\eqref{eq:dcs-action}, a single completed factor becomes
\begin{equation}
 I=-k\mathcal W[g]+k\int\d t\,\d x
 \Bigl[-b(\alpha,j_x)+\frac12b(j_t-\alpha,j_t-\alpha)-\frac12b(j_x,j_x)\Bigr].
\end{equation}
The algebraic equation for $\alpha$ gives $\alpha=j_t+j_x$, and substituting it yields the chiral WZW action~\eqref{eq:dcs-chiral-single}.  Using~\eqref{eq:app-wz-variation} and $\partial_tj_x-\partial_xj_t+[j_t,j_x]=0$, its variation is $\delta I_\chi=2k\int\d t\,\d x\,b(\epsilon,\partial_+j_x)$.

\subsection{Symplectic structure}
\label{app:na-symplectic}

The time-derivative terms of~\eqref{eq:dcs-chiral-single} give, with~\eqref{eq:app-wz-local}, the symplectic potential $1$-form
\begin{equation}
 \Theta_\chi
 =-k\int\d x\,b(j_x,\epsilon)
 -k\int\d x\,\varpi_{mn}(q)\,\delta q^m q'^n,
\end{equation}
where $\delta$ denotes the exterior derivative in field configuration space.
Then $\delta\epsilon=-\frac{1}{2}[\epsilon,\epsilon]$ where $\epsilon:=g^{-1}\delta g$.  The two terms then contribute to $\Omega=\delta\Theta$, the second through $\d\varpi=H_G$,
\begin{equation}
 \Omega_{\mathrm{kin}}
 =k\int\d x\,b(\epsilon,\partial_x\epsilon)
 -\frac{k}{2}\int\d x\,b(j_x,[\epsilon,\epsilon]),
 \qquad
 \Omega_{\mathrm{WZ}}
 =-\frac{k}{2}\int\d x\,b(j_x,[\epsilon,\epsilon]),
\end{equation}
which combine into~\eqref{eq:dcs-omega-chi}.  Its null directions satisfy $D_x\epsilon=0$, that is $\epsilon=g^{-1}\xi(t)g$, and correspond to the integration freedom $g\mapsto \ell(t)g$ of the spatial flatness constraint.  For $Q_v:=\int\d x\,b(v,j_x)$ with a test function $v(x)$, $\delta Q_v=-\int\d x\,b(D_xv,\epsilon)$, so the Hamiltonian vector field is $X_{Q_v}j_x=-D_xv/(2k)$, which gives the current algebra~\eqref{eq:dcs-affine}.

In the relative variables, with $\epsilon:=\mathsf B^{-1}\delta\mathsf B$, the first-order action~\eqref{eq:dcs-first} has
\begin{equation}
 \begin{aligned}
 \Theta&=\int\d x\,b(\pi,\epsilon)
 -k\int\d x\,\varpi_{mn}(q)\,\delta q^m q'^n,\\
 \Omega&=\int\d x\,
 \Bigl[b(\delta\pi,\epsilon)
 -\frac{1}{2}b\bigl(\pi+k J_x,[\epsilon,\epsilon]\bigr)\Bigr].
 \end{aligned}
 \label{eq:app-relative-omega}
\end{equation}
The term containing $\pi$ comes from varying the group frame, and the term containing $k J_x$ from the Wess--Zumino term.  The variation of~\eqref{eq:dcs-first} at fixed $\pi$ is
\begin{equation}
 \delta_{\mathsf B}S_{\mathrm{first}}
 =\int\d t\,\d x\,
 b\bigl(\epsilon,-\partial_+\pi+[\pi,J_+]-k[J_t,J_x]\bigr),
\end{equation}
so the $\pi$ equation $J_+=0$ implies $\partial_+\pi=0$.

\subsection{The flux redefinition}
\label{app:na-dirac}

The redefinition~\eqref{eq:dcs-flux-redefinition} contains $J_t$, so we check it canonically.  With $J=e_m(q)\,\d q^m$, define the mechanical momentum $p\in\mathfrak g$ of $\mathsf B$ by $\mathsf P_m=b(p,e_m)-k\varpi_{mn}q'^n$, where $\mathsf P_m$ is the canonical momentum of $q^m$, so that the symplectic potential is the first line of~\eqref{eq:app-relative-omega} with $\pi\to p$.  The Lagrangian of~\eqref{eq:dcs-flux}, with $\cQ=f\omega_+$, is
\begin{equation}
 \mathcal L=k\Bigl[-\frac12b(J_t,J_t)+\frac12b(J_x,J_x)+b(f,J_+)\Bigr]
 -k\varpi_{mn}\dot q^mq'^n,
\end{equation}
which gives $p=k(f-J_t)$ and a vanishing momentum $p_f$ of $f$.  The Legendre transform is
\begin{equation}
 H=\int\d x\Bigl[-\frac{b(p,p)}{2k}-\frac{k}{2}b(J_x,J_x)
 +b(f,p-k J_x)-\frac{k}{2}b(f,f)\Bigr].
\end{equation}
Preservation of $p_f=0$ requires $\chi:=p-k J_x-k f=0$.  Since $\{p_f,\chi\}\propto k b$ is non-degenerate, $p_f$ and $\chi$ are second class.  Eliminating them sets $f=p/k-J_x$ and gives
\begin{equation}
 H_{\mathrm{red}}=-\int\d x\,b(p,J_x),
 \qquad
 J_t=-J_x.
\end{equation}
On this surface~\eqref{eq:dcs-flux-redefinition} gives $p=\pi$.  The reduced Hamiltonian and symplectic form therefore coincide with those of~\eqref{eq:dcs-first} with independent $\pi$, including the Wess--Zumino contribution.

\subsection{The potential gauge}
\label{app:na-potential}

We write $\Sigma=\sigma\omega_+$, so that $\cF=f\omega_+$ with $f=\theta_--\sigma$.  The Lagrangian density of the potential--flux action~\eqref{eq:dcs-parent} is
\begin{equation}
 \mathcal L=k\Bigl[-\frac12b(J_t,J_t)+\frac12b(J_x,J_x)
 +b(J_+,\theta_--\sigma)\Bigr]
 -k\varpi_{mn}\dot q^mq'^n.
\end{equation}
The $\sigma$ equation is $J_+=0$, the $\mathsf B$ equation is~\eqref{eq:dcs-eom}, and with $\epsilon_{U_1}:=U_1^{-1}\delta U_1$ the $U_1$ equation,
\begin{equation}
 \delta_{U_1}S=-k\int\d t\,\d x\,
 b\bigl(\epsilon_{U_1},\partial_-J_++[\theta_-,J_+]\bigr),
\end{equation}
is a differential consequence of $J_+=0$, as required by the redundancy~\eqref{eq:dcs-redundancy}.  Canonically, let $p$ be the mechanical momentum of $\mathsf B$ as above and $P$ that of $U_1$, with symplectic potential $\int\d x\,b(P,U_1^{-1}\delta U_1)$.  Then
\begin{equation}
 p=k(f-J_t),
 \qquad
 P=k J_+,
 \qquad
 p_\sigma\approx0.
\end{equation}
The velocity Hessian in the $(\mathsf B,U_1)$ frames is $k\bigl(\begin{smallmatrix}-b&b\\ b&0\end{smallmatrix}\bigr)$ and is invertible, and the Hamiltonian density is
\begin{equation}
 \mathcal H=\frac{b(P,P)}{2k}+\frac{b(p,P)}k
 -b(p+P,J_x)+b(P,\theta_x+\sigma).
\end{equation}
Preservation of $p_\sigma\approx0$ gives the secondary constraint $P\approx0$.  With $P_u:=b(u,P)$, the mechanical momenta obey $\{P_u(x),P_v(y)\}=-P_{[u,v]}(x)\,\delta(x-y)$, and the $U_1$ equation gives $\dot P\simeq0$ on the constraint surface.  Hence $p_\sigma$ and $P$ are first class and generate the redundancy~\eqref{eq:dcs-redundancy}, and the reduced Hamiltonian is again $-\int\d x\,b(p,J_x)$.  Fixing $\sigma=0$ leaves the constraint $P\approx0$, that is $J_+=0$, together with the residual transformations that preserve the gauge.  This is the prescription that accompanies~\eqref{eq:dcs-potentials}.

To derive~\eqref{eq:dcs-potentials}, let $U_2=U_1\mathsf B^{-1}$, so that $U_2^{-1}\d U_2=\operatorname{Ad}_{\mathsf B}(\theta-J)$.  By invariance of $b$, the kinetic terms give
\begin{equation}
 -\frac{k}{2}b(\theta\wedge\star\theta)
 +\frac{k}{2}b\bigl((\theta-J)\wedge\star(\theta-J)\bigr)
 =\frac{k}{2}b(J\wedge\star J)-k\,b(J\wedge\star\theta),
\end{equation}
and~\eqref{eq:dcs-pw} applied to $U_1=U_2\mathsf B$, together with $b(J\wedge J)=0$, gives
\begin{equation}
 \mathcal W[U_1]-\mathcal W[U_2]
 =\mathcal W[\mathsf B]+\int_{\mathcal S}b(J\wedge\theta).
\end{equation}
Adding the first equation to $-k$ times the second reproduces both terms of $-k\,b\bigl(J\wedge(1+\star)\theta\bigr)$ in~\eqref{eq:dcs-parent} at $\Sigma=0$.  Finally, the equation of motion of $S_{\mathrm{WZW}}[g]$ is $\partial_+j_-=0$.  Since $\partial_+g\,g^{-1}=\operatorname{Ad}_g j_+$, the Maurer--Cartan identity makes this equivalent to $\partial_-(\partial_+g\,g^{-1})=0$, which is the equation used for $K_+$ in section~\ref{sec:na-parent}.
\bibliographystyle{JHEP}
\bibliography{refs}
\end{document}